\documentclass[11pt]{article}
\usepackage{amsmath,amssymb}
\usepackage{geometry}
\usepackage{booktabs,graphicx,array,multirow}
\usepackage[font=small,labelfont=bf]{caption}
\usepackage[sort,nocompress,space,noadjust]{cite}
\usepackage{amsthm,float}
\usepackage[hidelinks]{hyperref}
\newtheorem{theorem}{Theorem}

\newtheorem{lemma}[theorem]{Lemma}
\newtheorem{proposition}[theorem]{Proposition}
\newtheorem{corollary}[theorem]{Corollary}
\theoremstyle{definition}
\newtheorem{definition}[theorem]{Definition}
\DeclareMathOperator{\tr}{tr}
\DeclareMathOperator{\Spec}{Spec}
\DeclareMathOperator{\Var}{Var}
\DeclareMathOperator{\im}{im}
\DeclareMathOperator{\Lk}{Lk}
\newcommand{\RR}{\mathbb{R}}
\newcommand{\vB}{\overline B}
\newcommand{\vL}{\overline L}
\newcommand{\Ntwo}{\ensuremath{\mathrm{N}_2}}
\newcommand{\Otwo}{\ensuremath{\mathrm{O}_2}}
\newcommand{\KH}{\ensuremath{K_{\mathrm H}}}
\newcommand{\Db}{\ensuremath{D_{1\,\mathrm{bar}}}}
\newcommand{\Di}{\ensuremath{D_{\infty}}}
\newcommand{\angstrom}{\text{\normalfont\AA}}
\newcommand{\T}{^{\mathsf T}}

\newcommand{\tabstyle}{\centering\small\setlength{\tabcolsep}{2.5pt}}

\hypersetup{pdftitle={Local spectral moments for gas adsorption and diffusion in metal-organic frameworks},
  pdfauthor={Hongsong Feng, Wanying Bi, Xiugui Liu, and Jian Liu},
  pdfsubject={Spectra of simplicial Laplacians and prediction of nitrogen and oxygen properties},
  pdfkeywords={local Laplacian, spectral moments, persistent homology, metal-organic frameworks}}

\title{Local spectral moments for gas adsorption and diffusion in metal--organic frameworks}
\author{Hongsong Feng$^1$, Wanying Bi$^{2,3}$,
    Xiugui Liu$^{4}$,
    and Jian Liu$^{2,3}$\thanks{Corresponding author: Jian Liu (liujian@cqut.edu.cn).}\\
    $^1$ Department of Mathematics and Statistics,\\
		University of North Carolina at Charlotte, Charlotte, NC 28223, USA\\
    $^2$ Mathematical Science Research Center,\\
    Chongqing University of Technology, Chongqing 400054, P. R. China\\
    $^3$ School of Mathematical Sciences,\\
    Chongqing University of Technology, Chongqing 400054, P. R. China\\
    $^4$ School of Mathematical Sciences, Nankai University,\\
    Tianjin 300071, China
	}
\date{\today}

\begin{document}
\addtocontents{toc}{\protect\setcounter{tocdepth}{-2}}
\maketitle

\begin{abstract}
Gas adsorption and transport in metal--organic frameworks (MOFs) depend on both local chemical environments and the connectivity of the pore network. We introduce a local spectral moments (LSM) method to characterize metal-centered environments across multiple length scales. We show that the second spectral moments of neighborhood Laplacians can be exactly reconstructed from local Laplacian spectra. Local spectral moments are computed directly from simplex incidences without explicit Laplacian spectral decomposition, enabling efficient multiscale characterization. In a zinc-based MOF, LSM distinguishes two zinc sites that have the same number of neighbors at a given scale but differ in the spatial arrangement of surrounding oxygen atoms. We combined LSM with framework-scale element-resolved persistent homology (ERPH) to predict eight simulated adsorption and self-diffusion properties of nitrogen and oxygen across 5,595 MOFs. On matched data splits, adding LSM to ERPH raised the mean test $R^2$ from 0.808 to 0.825. The average gain was 0.030 for adsorption and 0.004 for self-diffusion. The largest gains were for nitrogen and oxygen uptake, highlighting the value of combining local structural information with framework-scale topology for adsorption prediction.
\end{abstract}


\setcounter{page}{1}
\newpage

\section{Introduction}

Metal--organic frameworks (MOFs) are porous crystals in which organic linkers connect metal ions or clusters into periodic networks. The choice and arrangement of these building blocks determine the pore structure and local chemical environments \cite{furukawa2013,moosavi2020diversity}. Gas selectivity in MOF membranes depends on differences in adsorption strength and diffusion rates \cite{daglar2020screening}. At low loading, the Henry constant is particularly sensitive to interactions between guest molecules and the framework. At finite pressures, gas uptake also depends on accessible pore volume. Pore connectivity and narrow passages influence self-diffusion \cite{krishnapriyan2021,orhan2022}.

Structural databases and simulations help researchers screen large collections of hypothetical and experimentally characterized MOFs \cite{wilmer2012large,chung2019}. A key challenge is to represent both the local chemistry and the pore network in a machine learning model. In one study of oxygen and nitrogen separation, models that combined descriptors of geometry, atom types, and chemistry gave the best overall predictions~\cite{orhan2022}.

Crystal graph convolutional networks represent local chemical environments by combining information from neighboring atoms~\cite{xie2018crystal}. MOFNet predicts adsorption isotherms from gas pressure and atomic features learned by a graph transformer~\cite{chen2022mofnet}. In \mbox{MOFTransformer}, an atomistic graph encodes local chemical environments and a three-dimensional energy grid maps guest--framework interactions across the pores~\cite{kang2023}.

Topological data analysis (TDA) characterizes the connectivity of porous materials across length scales. Persistent homology tracks when connected components, loops, and cavities appear and disappear along a filtration \cite{zomorodian2005}. These features complement geometric descriptors such as pore volume and pore diameter. Applications include comparing pore geometries~\cite{lee2017}, predicting methane and carbon dioxide adsorption in combination with chemical word embeddings~\cite{krishnapriyan2021}, and screening MOFs for xylene adsorption~\cite{yang2026pore}.

Category-specific topological learning (CSTL) uses element-resolved persistent homology (ERPH) to capture chemical composition. It groups atoms by element and builds a separate filtration for each group \cite{chen2025}. Persistent commutative algebra tracks maximal simplices and simplex counts along a filtration through facet intervals and $f$-vectors~\cite{khaemba2026commutative}. The interaction topological transformer (ITT) builds on persistent interaction homology~\cite{liu2026interaction}. ITT uses a crystal graph convolutional network to learn an embedding for each atom. It combines these embeddings with topological descriptors of the entire framework, individual element groups, and interactions between pairs of groups~\cite{chen2026}.

Recent studies combine the topology of the entire framework with descriptions of local environments around metal sites. Combining persistent Mayer homology of these neighborhoods with ERPH improved predictions of nitrogen and oxygen adsorption and self-diffusion~\cite{khaemba2026}. Another approach combines metal-centered metric magnitude with persistent homology to predict the same properties~\cite{bi2026mcmm}. How can we distinguish neighborhoods with the same Betti numbers and simplex counts at a given radius? For example, two neighborhoods with the same numbers of edges and triangles have the same average number of triangles per edge. Yet they can differ in how many pairs of triangles share an edge.

Laplacian spectra quantify these incidence patterns. The kernels of persistent Laplacians encode persistent homology, and their nonzero eigenvalues carry additional geometric information \cite{wang2020spectral,memoli2022}. These spectral descriptors have been used to predict protein--ligand binding affinities \cite{meng2021persistent,liu2021persistent}. Conventional persistent Laplacians describe two nested complexes without selecting a specific vertex.

Local Laplacians describe the topology and geometry of a simplicial complex near a vertex~\cite{liu2026local}. Defined on relative chain complexes, they encode local homology in their kernels and simplex incidence relations in their nonzero spectra. Up to a degree shift, persistent local Laplacians are unitarily equivalent to persistent Laplacians of the corresponding links. Spectra at different vertices can be computed in parallel. Persistent local Laplacian spectra have been used to predict protein--ligand binding affinities~\cite{liu2026binding}. For directed graphs, the local path Laplacian characterizes paths near a set of marked vertices~\cite{liu2026localpath}. Its persistent version captures directional interactions in protein--ligand complexes across distance thresholds~\cite{feng2026localpath}.

Simplex counts determine the zeroth and first spectral moments of neighborhood Laplacians. The second moments also reflect how simplices share faces. We show how to reconstruct these second moments exactly from the local Laplacian spectra at all vertices. Our algorithm updates these moments from simplex incidence counts in a single pass through the filtration. It does not require constructing Laplacian matrices or computing eigenvalues.

We use local spectral moments (LSM) to characterize how atoms are arranged around metal sites at multiple length scales. We combine LSM with framework-scale ERPH to predict eight simulated adsorption and self-diffusion properties of nitrogen and oxygen across 5,595 MOFs. On matched data splits, adding LSM raised the mean test $R^2$ from 0.808 to 0.825. Test $R^2$ increased on all ten splits for each of the four adsorption tasks, with the largest average gains for nitrogen and oxygen uptake. LSM summarizes variation among metal environments separately for carbon atoms, potential donor atoms, and all heavy atoms. These local descriptors complement the topology of the full framework, particularly for adsorption prediction.

The paper is organized as follows. Section~\ref{sec:results} shows how LSM distinguishes metal environments and evaluates its predictive performance. Section~\ref{sec:methods} presents the reconstruction identities, the algorithm, and the prediction protocol. Section~\ref{sec:discussion} discusses the findings and their limitations. Section~\ref{sec:conclusion} summarizes the main conclusions.

\section{Results}
\label{sec:results}

\begin{figure}[!t]
\centering
\includegraphics[width=\linewidth]{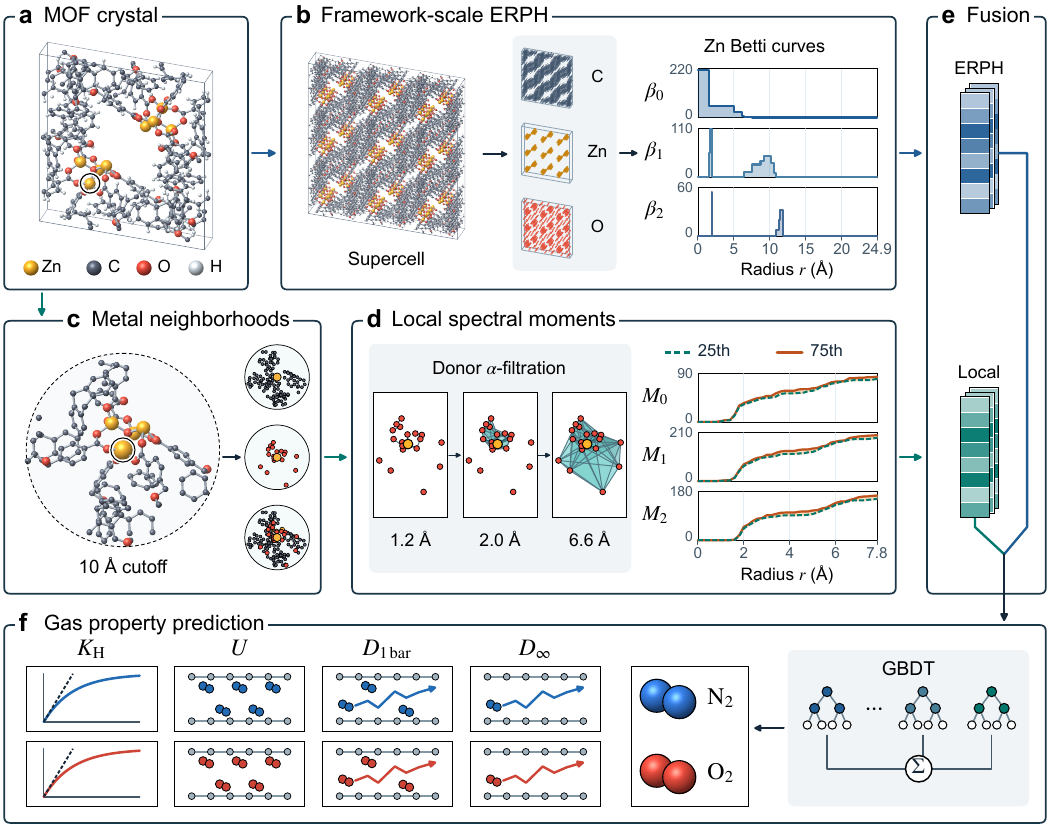}
\caption{\textbf{LSM workflow for gas property prediction.} \textbf{a} Solvent-removed unit cell of the zinc framework (CSD refcode WIRMOB). \textbf{b} Three of the nine ERPH point clouds and the Betti curves for zinc. \textbf{c} Carbon, potential-donor, and heavy-atom neighborhoods of the circled zinc site, from top to bottom. \textbf{d} Growth of the donor alpha complex with increasing radius. Shading marks triangles. The curves show the 25th and 75th percentiles of each moment across four distinct donor environments. \textbf{e} Concatenation of ERPH and local features. \textbf{f} Separate GBDT models predict the Henry constant ($K_{\mathrm{H}}$), uptake ($U$), and self-diffusivity at 1~bar ($D_{1\,\mathrm{bar}}$) and infinite dilution ($D_{\infty}$) for each gas.}
\label{fig:overview}
\end{figure}

The LSM model combines 6,750 framework-scale ERPH features with 720 metal-centered spectral moment features (\autoref{fig:overview}). We constructed the ERPH features following Chen et~al.~\cite{chen2025} (Supporting Information, Section~S1.2). We trained a separate gradient-boosted decision tree (GBDT) model for each of the eight adsorption and self-diffusion tasks.

We illustrate the workflow using WIRMOB, a zinc carboxylate framework listed in the Cambridge Structural Database (CSD). Its $\mathrm{Zn}_4\mathrm{O}$ clusters provide two zinc sites with identical Betti numbers and simplex counts at a given radius.

\subsection{Metal-centered local spectral moments}

We use local Laplacian theory~\cite{liu2026local} to characterize the neighborhood of each metal atom. At each metal site we form three clouds, each containing the metal and one group of neighbors within $10\,\text{\normalfont\AA}$ (carbon atoms, potential donors, or all heavy atoms), including periodic images. As $r$ grows, edges, triangles, and tetrahedra enter the alpha complex $K_r$ on the same $V$ vertices.

\begin{samepage}
For the combinatorial Laplacians $L_k(r)$ of $K_r$, the second spectral moments per vertex are
\begin{equation}
 M_0(r)=\frac{\operatorname{tr}(L_0(r)^2)}{V},\qquad
 M_1(r)=\frac{\operatorname{tr}(L_1(r)^2)}{V},\qquad
 M_2(r)=\frac{\operatorname{tr}(L_2(r)^2)}{V}.
\label{eq:features}
\end{equation}
\end{samepage}
Here $L_k(r)$ acts on the entire neighborhood. The vertex-local spectra in degrees $0$ through $k$ at all $V$ vertices determine $M_k(r)$ exactly (Section~\ref{sec:theory}).

\begin{figure}[!htbp]
\centering
\includegraphics[width=\linewidth]{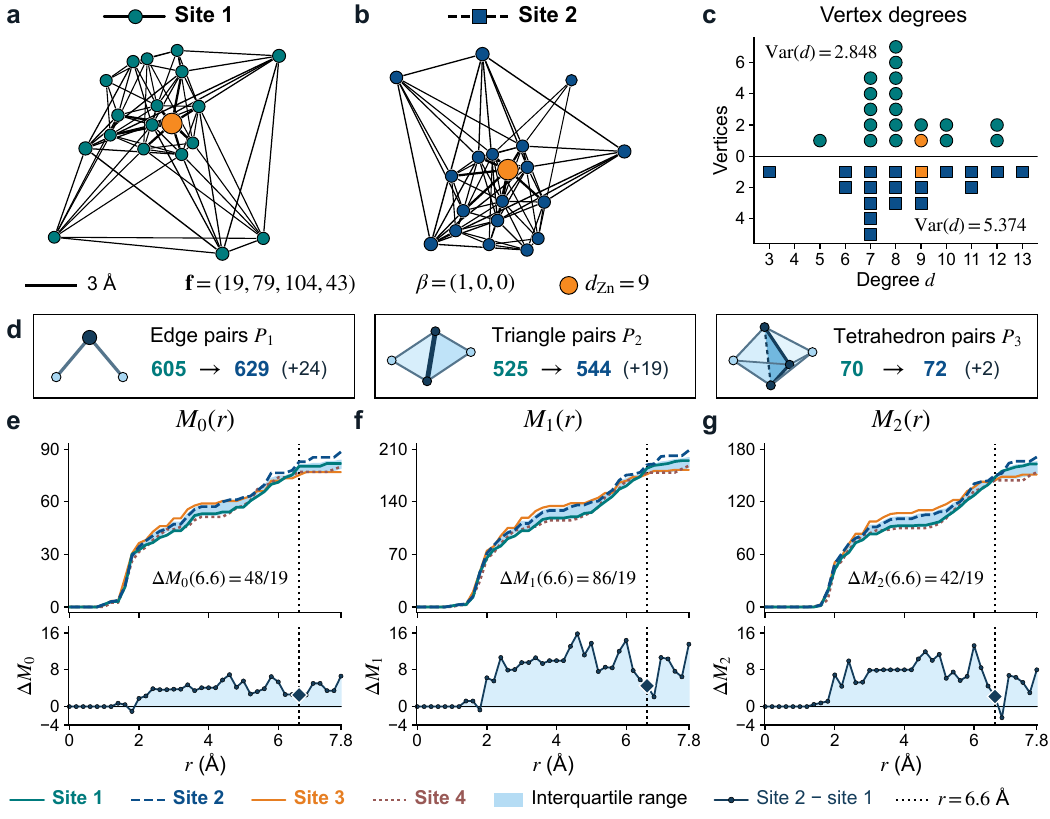}
\caption{\textbf{Spectral moments distinguish two zinc environments in WIRMOB.} \textbf{a,b} Donor alpha complexes at $r=6.6\,\text{\normalfont\AA}$ with identical simplex counts $\mathbf f$ and Betti numbers $\beta$. Thick edges meet the zinc vertex, shown in orange in panels a--c. \textbf{c} Each symbol represents one vertex at site~1 (above) or site~2 (below). \textbf{d} Counts of unordered simplex pairs sharing a vertex, edge or triangle. Arrows run from site~1 to site~2. \textbf{e--g} Upper plots show the moments and their interquartile range across four environments at 40 radii. Lower plots show $\Delta M_k=M_k^{(2)}-M_k^{(1)}$ on a common scale. Diamonds mark $r=6.6\,\text{\normalfont\AA}$.}
\label{fig:example}
\end{figure}

At each of 40 radii, we compute the moments from incidence counts and take their lower and upper quartiles across distinct environments in each channel (Section~\ref{sec:aggregation}), giving $3\times3\times40\times2=720$ local features. The eight zinc sites in the two $\mathrm{Zn}_4\mathrm{O}$ clusters of the WIRMOB unit cell yield four distinct donor environments (Section~\ref{sec:cloud}). Figure~\ref{fig:example} compares two of them.

At $r=6.6\,\text{\normalfont\AA}$, the two complexes each have 19 vertices, 79 edges, 104 triangles, 43 tetrahedra and Betti vector $(1,0,0)$. Their first spectral moments agree in all three degrees (Section~\ref{sec:theory}). Both zinc vertices have degree nine, yet the degrees across the neighborhood range from 5 to 12 at site 1 and from 3 to 13 at site 2 (\autoref{fig:example}a--c).

The two complexes differ in how their simplices meet. The number of unordered pairs of edges that share a vertex rises from 605 at site 1 to 629 at site 2 (\autoref{fig:example}d). Exactly $\binom{9}{2}=36$ pairs meet at zinc in each complex, so the increase of 24 comes entirely from the surrounding atoms. Site 2 also has 19 more pairs of triangles sharing an edge and two more pairs of tetrahedra sharing a triangle.

Each pair contributes twice to the relevant traces (\autoref{eq:counts}). Since the simplex counts agree, the second moments differ by
\[
 \Delta M_0=\frac{2\times24}{19}=\frac{48}{19},\qquad
 \Delta M_1=\frac{2(24+19)}{19}=\frac{86}{19},\qquad
 \Delta M_2=\frac{2(19+2)}{19}=\frac{42}{19}.
\]
Here $\Delta M_k$ denotes the value at site 2 minus that at site 1 (\autoref{fig:example}e--g). The increase in $M_0$ equals the increase in vertex degree variance (\autoref{eq:degree}).

Both sites average $312/79$ triangles per edge. At site 1, two edges belong to just one triangle and no edge belongs to more than seven. At site 2, four edges belong to just one triangle and one edge belongs to eight. The variance of the number of triangles per edge increases by $38/79$ (\autoref{eq:incidence}). This change accounts for $38/42$ (90.5\%) of the increase in $M_2$. The rest comes from tetrahedra sharing triangles (Supporting Information, Section~S2.3).

At this radius, the four ordered $M_0$ values are 75.29, 77.16, 80.32, and 82.84. Linear interpolation of the unrounded values gives quartiles of 76.69 and 80.95 (\autoref{fig:example}e).

\subsection{Prediction of nitrogen and oxygen properties}

We evaluated LSM on the eight nitrogen and oxygen adsorption and self-diffusion tasks studied previously~\cite{chen2025,khaemba2026}, using structures from CoRE MOF 2019~\cite{chung2019}. The mean test coefficient of determination ($R^2$) was 0.825. Table~\ref{tab:main} also reports the mean absolute error (MAE) and root mean squared error (RMSE) for each task.

\begin{table}[!htbp]
\centering
\small
\setlength{\tabcolsep}{4pt}
\renewcommand{\arraystretch}{1.10}
\caption{\textbf{Test performance of LSM.} We averaged scores over ten splits and ten model seeds per split. SD is the sample standard deviation of the ten split means of $R^2$. MAE and RMSE are in $10^{-7}$~$\mathrm{mol}\,\mathrm{kg}^{-1}\,\mathrm{Pa}^{-1}$ for the Henry constant, $10^{-2}$~$\mathrm{mol}\,\mathrm{kg}^{-1}$ for uptake, and $10^{-5}$~$\mathrm{cm}^{2}\,\mathrm{s}^{-1}$ for self-diffusivity.}
\label{tab:main}
\begin{tabular*}{\linewidth}{@{\extracolsep{\fill}}lrrrrr@{}}
\toprule
Task & MOFs & Test $R^2$ & SD & MAE & RMSE \\
\midrule
Henry constant ($\mathrm{N}_2$) & 4,745 & 0.82 & 0.02 & 4.73 & 6.95 \\
Henry constant ($\mathrm{O}_2$) & 5,031 & 0.87 & 0.01 & 4.54 & 6.86 \\
Uptake ($\mathrm{N}_2$) & 5,126 & 0.83 & 0.02 & 4.53 & 6.71 \\
Uptake ($\mathrm{O}_2$) & 5,253 & 0.89 & 0.01 & 4.08 & 6.09 \\
\midrule
Self-diffusivity ($\mathrm{N}_2$, 1~bar) & 5,061 & 0.79 & 0.02 & 3.39 & 4.61 \\
Self-diffusivity ($\mathrm{O}_2$, 1~bar) & 5,221 & 0.81 & 0.03 & 3.26 & 4.58 \\
Self-diffusivity ($\mathrm{N}_2$, infinite dilution) & 5,187 & 0.80 & 0.02 & 3.76 & 5.13 \\
Self-diffusivity ($\mathrm{O}_2$, infinite dilution) & 5,092 & 0.79 & 0.02 & 3.34 & 4.57 \\
\bottomrule
\end{tabular*}
\end{table}

Table~\ref{tab:literature} compares LSM with four published benchmarks. Source denotes the descriptor-based models of Orhan et~al.~\cite{orhan2022}. Scratch and ITT denote the interaction topological transformer trained from scratch and fine-tuned after pretraining, respectively~\cite{chen2026}. ERPH uses only framework-scale features~\cite{chen2025}.

\begin{table}[!htbp]
\centering
\small
\setlength{\tabcolsep}{4pt}
\renewcommand{\arraystretch}{1.10}
\caption{\textbf{Test $R^2$ on each study's own test sets.} Chen et~al.~\cite{chen2026} report Source in Table~1 and Scratch and ITT in Table~S6. ERPH scores are from Ref.~\cite{chen2025}. The mean gives equal weight to all eight tasks and uses published scores for the benchmarks and unrounded scores for LSM. Boldface marks maxima at the displayed precision.}
\label{tab:literature}
\begin{tabular*}{\linewidth}{@{\extracolsep{\fill}}lrrrrr@{}}
\toprule
Task & Source & Scratch & ERPH & ITT & LSM \\
\midrule
Henry constant ($\mathrm{N}_2$) & 0.70 & 0.80 & 0.80 & \textbf{0.82} & \textbf{0.82} \\
Henry constant ($\mathrm{O}_2$) & 0.74 & 0.85 & 0.83 & 0.86 & \textbf{0.87} \\
Uptake ($\mathrm{N}_2$) & 0.71 & 0.82 & 0.79 & \textbf{0.83} & \textbf{0.83} \\
Uptake ($\mathrm{O}_2$) & 0.74 & 0.85 & 0.85 & 0.87 & \textbf{0.89} \\
\midrule
Self-diffusivity ($\mathrm{N}_2$, 1~bar) & 0.76 & 0.77 & 0.80 & \textbf{0.81} & 0.79 \\
Self-diffusivity ($\mathrm{O}_2$, 1~bar) & 0.74 & 0.71 & \textbf{0.82} & 0.76 & 0.81 \\
Self-diffusivity ($\mathrm{N}_2$, infinite dilution) & 0.76 & 0.78 & 0.80 & \textbf{0.82} & 0.80 \\
Self-diffusivity ($\mathrm{O}_2$, infinite dilution) & 0.78 & 0.75 & \textbf{0.79} & \textbf{0.79} & \textbf{0.79} \\
\midrule
Overall mean & 0.741 & 0.790 & 0.810 & 0.819 & \textbf{0.825} \\
\bottomrule
\end{tabular*}
\end{table}

Among the models in Table~\ref{tab:literature}, LSM had the highest mean test $R^2$ (0.825), followed by ITT (0.819) and ERPH (0.810). LSM led for the $\mathrm{O}_2$ Henry constant (0.87) and uptake (0.89) and matched ITT to two decimal places for both $\mathrm{N}_2$ adsorption tasks. For self-diffusion, ITT led on both $\mathrm{N}_2$ tasks and ERPH led for $\mathrm{O}_2$ at 1~bar.

Because the studies used different test sets, we assessed the contribution of the local features on matched splits (Section~\ref{sec:controls}).

\textbf{Errors at the extremes.}
Figure~\ref{fig:performance}a compares predictions with simulations on one test split per task. LSM tended to overpredict low values and underpredict high values in all eight tasks. We averaged $\widehat y-y$ within the bottom and top deciles of simulated values, then across seeds and splits. For the $\mathrm{O}_2$ Henry constant the mean errors were $+3.14\times10^{-7}$ and $-9.89\times10^{-7}$~$\mathrm{mol}\,\mathrm{kg}^{-1}\,\mathrm{Pa}^{-1}$, or $+0.69$ and $-2.18$ times the overall MAE (\autoref{fig:performance}b). Grouping by simulated value does not measure calibration at a given prediction.

\subsection{Contribution of local moments on matched splits}
\label{sec:controls}

\begin{figure}[!htbp]
\centering
\includegraphics[width=\linewidth]{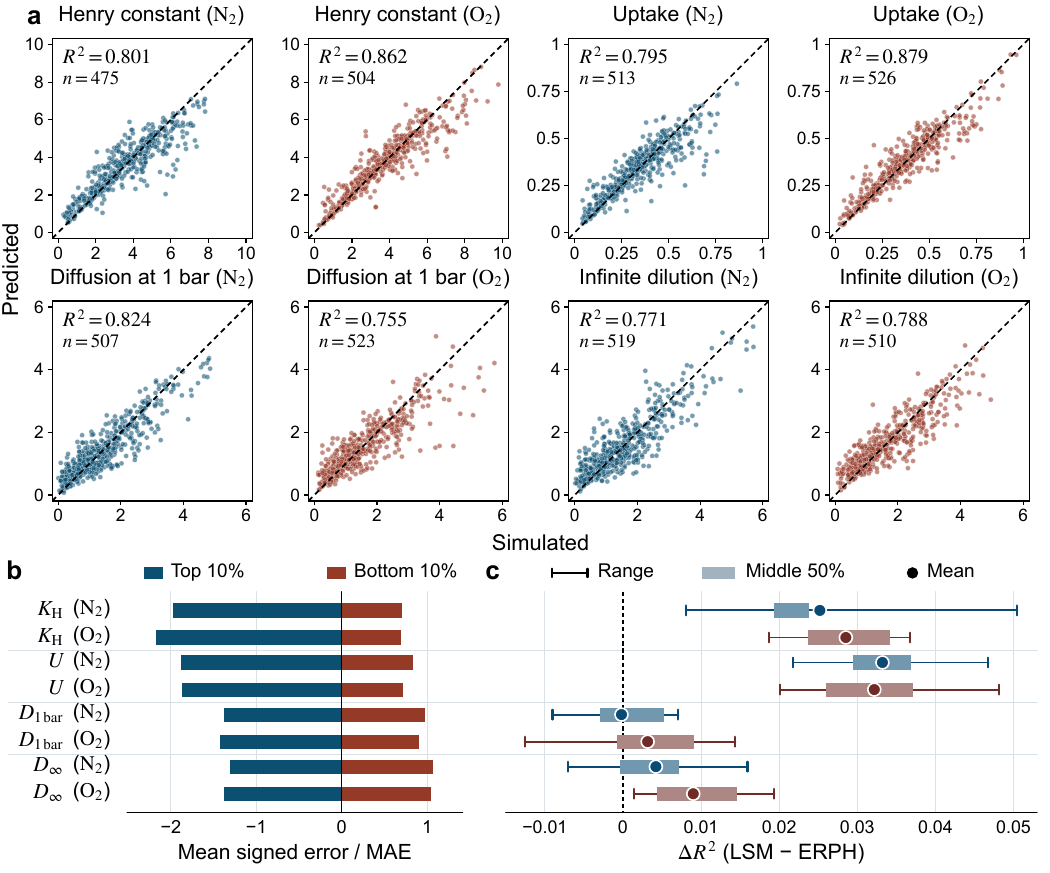}
\caption{\textbf{LSM predictions for eight gas--property pairs.} \textbf{a} Predicted versus simulated values for one fit per task (split seed 23, model seed 13). Dashed lines mark equality. Units on both axes are $10^{-6}$~$\mathrm{mol}\,\mathrm{kg}^{-1}\,\mathrm{Pa}^{-1}$ for $K_{\mathrm{H}}$, $\mathrm{mol}\,\mathrm{kg}^{-1}$ for $U$ and $10^{-4}$~$\mathrm{cm}^{2}\,\mathrm{s}^{-1}$ for $D_{1\,\mathrm{bar}}$ and $D_{\infty}$. \textbf{b} Mean signed errors in the top and bottom deciles of simulated values, averaged over ten splits and ten model seeds and divided by each task's overall MAE. \textbf{c} Difference in test $R^2$ between LSM and refitted ERPH, averaged over seeds within each split. Thin lines span the ten split differences, thick bars show the interquartile range and dots mark the mean. Rows in \textbf{b,c} follow the order in \textbf{a} and Table~\ref{tab:controls}. Figure~S3 shows the individual differences.}
\label{fig:performance}
\end{figure}

Adding local spectral moments to ERPH raised the mean test $R^2$ from 0.8077 to 0.8246 (\autoref{tab:controls}). For each task, we evaluated both models on the same ten splits and averaged the scores over ten model seeds per split. LSM outperformed ERPH on all 40 adsorption task--split pairs and on 29 of the 40 self-diffusion pairs (\autoref{fig:performance}c and Table~S8). Only $\mathrm{N}_2$ self-diffusion at 1~bar showed a decrease in mean test $R^2$ ($-0.0002$).

The mean gain in test $R^2$ was 0.0298 across the four adsorption tasks and 0.0041 across the four self-diffusion tasks. The largest gains were for $\mathrm{N}_2$ and $\mathrm{O}_2$ uptake (0.0332 and 0.0322, respectively).

We compared first and second moments on the same ten splits using one model seed, the same ERPH features and 720 local features (Table~S7). For $\mathrm{N}_2$ and $\mathrm{O}_2$, respectively, second moments raised mean test $R^2$ by 0.00109 and 0.00047 for the Henry constant and by 0.00224 and 0.00052 for uptake. These gains were small compared with those from adding local features to ERPH.

\begin{table}[!htbp]
\centering
\small
\setlength{\tabcolsep}{4pt}
\renewcommand{\arraystretch}{1.10}
\caption{\textbf{Mean test $R^2$ on ten matched splits with ten seeds per split.} We computed $\Delta R^2$ (LSM minus refitted ERPH) before rounding and weighted all tasks equally. The slight decrease for $\mathrm{N}_2$ self-diffusion at 1~bar rounds to 0.000.}
\label{tab:controls}
\begin{tabular*}{\linewidth}{@{\extracolsep{\fill}}lrrr@{}}
\toprule
Task & ERPH & LSM & $\Delta R^2$ \\
\midrule
Henry constant ($\mathrm{N}_2$) & 0.793 & 0.818 & $+0.025$ \\
Henry constant ($\mathrm{O}_2$) & 0.837 & 0.865 & $+0.029$ \\
Uptake ($\mathrm{N}_2$) & 0.794 & 0.827 & $+0.033$ \\
Uptake ($\mathrm{O}_2$) & 0.855 & 0.887 & $+0.032$ \\
\midrule
Self-diffusivity ($\mathrm{N}_2$, 1~bar) & 0.794 & 0.794 & $0.000$ \\
Self-diffusivity ($\mathrm{O}_2$, 1~bar) & 0.809 & 0.812 & $+0.003$ \\
Self-diffusivity ($\mathrm{N}_2$, infinite dilution) & 0.797 & 0.801 & $+0.004$ \\
Self-diffusivity ($\mathrm{O}_2$, infinite dilution) & 0.783 & 0.792 & $+0.009$ \\
\midrule
Overall mean & 0.808 & 0.825 & $+0.017$ \\
\bottomrule
\end{tabular*}
\end{table}

\section{Methods}
\label{sec:methods}

\subsection{MOF datasets and alpha filtrations}
\label{sec:cloud}

We matched the eight filtered 2STD datasets released by Orhan et~al.~\cite{orhan2022} to all-solvent-removed CoRE MOF 2019 structures~\cite{chung2019} by MOF reference code. We retained all 40,716 simulated values for 5,595 frameworks. Task sizes differ from those reported by Chen et~al.~\cite{chen2025} (Table~S3). Each framework has the same structural features across gases and properties.

\begin{samepage}
For a finite point cloud $P\subset\mathbb R^3$ in general position, let $\operatorname{Vor}_P(x)$ be the Voronoi cell of $x$ and $\overline B(x,r)$ the closed ball of radius $r$ centered at $x$. Restricting each ball to its Voronoi cell gives the alpha complex~\cite{edelsbrunner1994}
\begin{equation}
 K_r(P)=\operatorname{Nerve}\!\left\{\overline B(x,r)\cap\operatorname{Vor}_P(x):x\in P\right\}.
 \label{eq:alpha}
\end{equation}
\end{samepage}
In this nerve, vertices span a simplex if their restricted balls share a point. Increasing $r$ gives a filtration. For both framework and local clouds, including degenerate configurations, we used the Delaunay triangulation and alpha filtration from GUDHI 3.13.0 in safe precision~\cite{gudhi}. A squared filtration value $t$ gives entry radius $\sqrt{\max(0,t)}$.

For ERPH, we replicated the cell along each lattice vector to a target length of $64\,\text{\normalfont\AA}$ (Section~S1.2). We filtered eight element groups separately and the entire supercell as a ninth cloud (\autoref{fig:overview}b and Table~S1). Sampling Betti numbers over $\mathbb F_{11}$ in degrees zero through two at $r=0,0.1,\ldots,24.9\,\text{\normalfont\AA}$ gave $9\times3\times250=6{,}750$ features. Empty clouds contributed zeros.

The unit cells contain 79,661 metal sites spanning 56 elements. At metal site $a$ with position $x_a$, we selected periodic images within $10\,\text{\normalfont\AA}$ (\autoref{fig:overview}c). Let $\Lambda$ be the translation lattice, $x_j$ and $e_j$ the position and element of atom $j$, and $S_c$ the elements of channel $c$. In angstroms, the local cloud is
\begin{equation}
 P_{a,c}=\{0\}\cup
 \{x_j+\ell-x_a : \ell\in\Lambda,\ e_j\in S_c,\
               0<\|x_j+\ell-x_a\|\le 10\}.
 \label{eq:cloud}
\end{equation}
Each cloud contains the central metal at the origin. The three channels select carbon atoms, potential donors (N, O, S, Se, P, F, Cl, Br and I) or all nonhydrogen atoms. Potential donors need not be bonded to the metal. We merged positions of the same element within $10^{-8}\,\text{\normalfont\AA}$, giving the central metal priority.

Within each framework and channel, two clouds were equivalent if a bijection preserved the anchor, element labels and all pairwise distances rounded to $10^{-6}\,\text{\normalfont\AA}$~\cite{khaemba2026}. We kept the first site in each class and pooled all representatives with equal weight across metal elements. This yielded 62,288 clouds across 16,785 framework--channel pairs (Table~S5).

We fixed the atoms selected by the $10\,\text{\normalfont\AA}$ cutoff and sampled the full alpha complex at $r=0,0.2,\ldots,7.8\,\text{\normalfont\AA}$. Simplices away from the metal also contribute. The 195 clouds containing only the metal have zero moments in all three degrees.

\begin{figure}[!t]
\centering
\includegraphics[width=\linewidth]{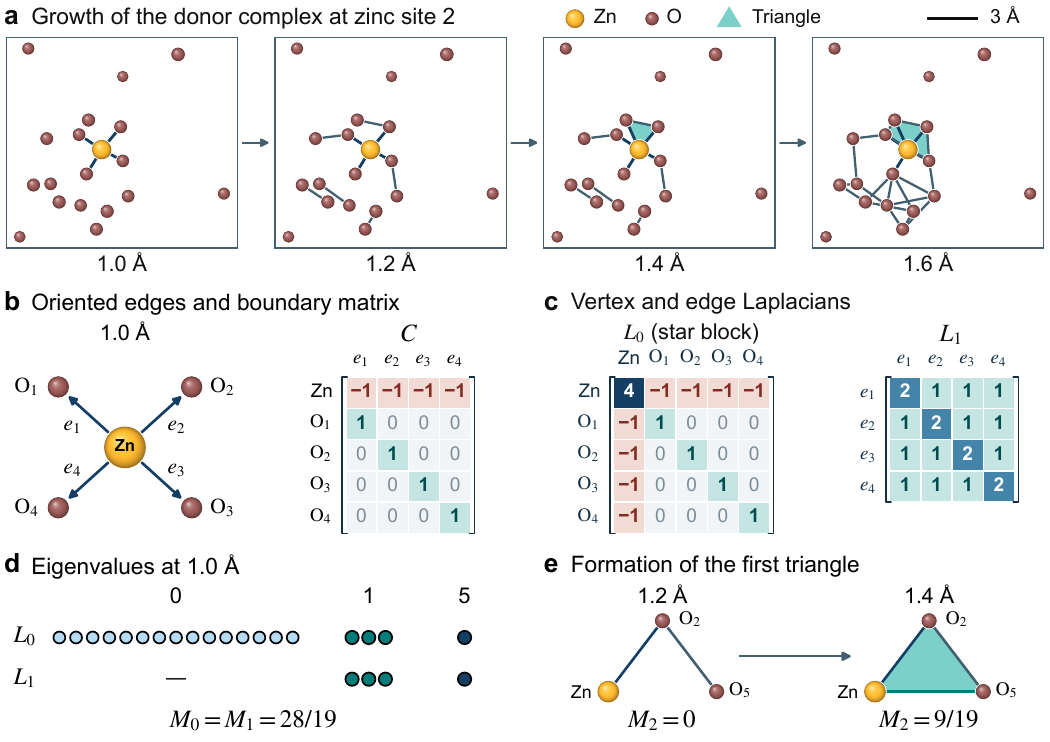}
\caption{\textbf{From a zinc neighborhood to local spectral moments.} \textbf{a} The same 19 atoms at four filtration radii in WIRMOB. \textbf{b} Four edges point from zinc to oxygen at $1.0\,\text{\normalfont\AA}$. The matrix $C$ contains the nonzero rows of the boundary matrix. \textbf{c} The block of $L_0$ for the five connected vertices and the full edge Laplacian $L_1$. \textbf{d} Each circle represents one eigenvalue of the full Laplacian in that row. Light blue circles denote zeros. \textbf{e} The $\mathrm{Zn}$--$\mathrm{O}_5$ edge closes a cycle at $1.311\,\text{\normalfont\AA}$. The triangle enters the alpha complex at $1.337\,\text{\normalfont\AA}$. All moments use the full 19-vertex cloud.}
\label{fig:calculation}
\end{figure}

\subsection{Local Laplacians and spectral moments}
\label{sec:theory}

Figure~\ref{fig:calculation}a follows the 19 vertices of the donor cloud at zinc site~2 in WIRMOB (\autoref{fig:example}b). At radius $r$, let $f_j$ count the $j$-simplices and $V=f_0$. Each column of the signed boundary matrix $B_j$ records the oriented facets of one $j$-simplex. With $B_0=0$, the degree-$k$ Laplacian is
\begin{equation}
 L_k=B_k^{\mathsf{T}} B_k+B_{k+1}B_{k+1}^{\mathsf{T}},\qquad k=0,1,2.
 \label{eq:lap}
\end{equation}
The two terms of $L_1$ describe how edges meet at vertices and how they bound triangles. Degree $k$ specifies the simplex dimension and moment order specifies the eigenvalue power.

Since $L_k$ is real and symmetric, its second moment per vertex is
\begin{equation}
 M_k=\frac{1}{V}\sum_{i=1}^{f_k}\lambda_{k,i}^2
     =\frac{\operatorname{tr}(L_k^2)}{V}
     =\frac{\|L_k\|_{\mathrm F}^2}{V}.
 \label{eq:frob}
\end{equation}
Here $\lambda_{k,i}$ are the eigenvalues of $L_k$, counted with multiplicity. Normalizing by $V$ retains the number $f_k/V$ of simplices per vertex. If no $k$-simplices are present, $M_k=0$.

At $r=1.0\,\text{\normalfont\AA}$, zinc and four oxygen atoms form a star (\autoref{fig:calculation}b). Orienting $e_i$ from zinc to $\mathrm{O}_i$ gives $-1$ at zinc and $+1$ at $\mathrm{O}_i$ in $B_1$. Removing the 14 zero rows for isolated atoms leaves a $5\times4$ matrix $C$. With connected vertices first, $L_0=CC^{\mathsf{T}}\oplus 0_{14}$. There are no triangles, so $B_2=0$ and $L_1=C^{\mathsf{T}} C$ (\autoref{fig:calculation}c).

The matrix $C^{\mathsf{T}} C$ is the identity plus the $4\times4$ all-ones matrix. Its eigenvalues are $5$ along the all-ones vector and $1$ in the three perpendicular directions. The vertex Laplacian has the same positive eigenvalues and 15 zeros, one per component (\autoref{fig:calculation}d). Thus
\[
 \operatorname{tr}(L_0^2)=\operatorname{tr}(L_1^2)=3\times 1^2+5^2=28,\qquad
 M_0=M_1=28/19,\quad M_2=0.
\]

The zeroth moment $f_k/V$ counts simplices per vertex. Each column of $B_j$ for $j\geq1$ has $j+1$ entries of magnitude one, so the first moments are
\[
 \frac{1}{V}\big(\operatorname{tr} L_0,\operatorname{tr} L_1,\operatorname{tr} L_2\big)
 =\frac{1}{V}\big(2f_1,\,2f_1+3f_2,\,3f_2+4f_3\big).
\]
Among nonnegative integer orders, two is the lowest that can distinguish complexes with equal simplex counts. For vertex degrees $d(v)$ with mean $\overline d=2f_1/V$,
\begin{equation}
 M_0=\frac1V\sum_v\big(d(v)^2+d(v)\big)
     =\overline d^{\,2}+\overline d+\operatorname{Var}(d).
 \label{eq:degree}
\end{equation}
Here $\operatorname{Var}(d)$ includes isolated vertices. In \autoref{fig:calculation}b, zinc contributes $4^2+4=20$ and the four connected oxygens contribute $4(1^2+1)=8$, recovering the trace of 28. At fixed vertex and edge counts, only the degree variance can change $M_0$ (Supporting Information, Corollary~S4).

For example, a path and a star on four vertices both have three edges, mean degree $3/2$ and Betti vector $(1,0,0)$. Their degree variances are $1/4$ and $3/4$, respectively, so $M_0$ increases from $4$ to $9/2$ when the three edges meet at a single vertex.

To extend this interpretation to higher degrees, let $P_1$, $P_2$ and $P_3$ count pairs of edges meeting at a vertex, triangles sharing an edge and tetrahedra sharing a triangle, respectively. In $B_j^{\mathsf{T}} B_j$, each diagonal entry is $j+1$. Each unordered pair sharing a facet gives two off-diagonal entries of magnitude one. All other entries vanish. Since $B_kB_{k+1}=0$, the two terms of $L_k$ contribute separately to the trace of its square. With $Z_0=0$, we obtain
\begin{equation}
 Z_j=(j+1)^2 f_j+2P_j,\qquad j=1,2,3,\qquad
 M_k=\frac{Z_k+Z_{k+1}}{V},\qquad k=0,1,2.
 \label{eq:counts}
\end{equation}
Let $d_j(\tau)$ count the $j$-simplices containing a $(j-1)$-face $\tau$. When $f_{j-1}>0$, the mean of $d_j$ over all such faces, including those with count zero, is $(j+1)f_j/f_{j-1}$. Two complexes with identical simplex counts therefore have equal means. Expanding $P_j=\sum_\tau\binom{d_j(\tau)}{2}$ and taking differences gives
\begin{equation}
 2\Delta P_j=f_{j-1}\,\Delta\operatorname{Var}(d_j).
 \label{eq:incidence}
\end{equation}
Here $\operatorname{Var}$ denotes population variance. In \autoref{fig:example}d the 19 extra pairs of triangles across 79 edges give $\Delta\operatorname{Var}(d_2)=38/79$. The two extra pairs of tetrahedra across 104 triangles give $\Delta\operatorname{Var}(d_3)=4/104$ (Supporting Information, Lemma~S3 and Corollary~S4).

\textbf{Reconstruction from vertex-local spectra.} To describe the topology around a vertex $v$ of $K=K_r(P_{a,c})$, let $K-v$ be the subcomplex of simplices omitting $v$. The relative chain complex of $(K,K-v)$ retains the simplices containing $v$. We restrict the rows and columns of each $B_j$ to these simplices before applying \autoref{eq:lap} to form the vertex-local Laplacian $\overline L_{k,v}$~\cite{liu2026local}.

The link $\operatorname{Lk}_K(v)=\{\tau\in K-v:\tau\cup\{v\}\in K\}$ records how the neighbors of $v$ meet through simplices containing $v$. Its vertices correspond to edges incident to $v$, and its edges correspond to triangles containing $v$. With real coefficients, the zero eigenspace of the vertex-local Laplacian satisfies
\begin{equation}
 \ker\overline L_{k,v}\cong H_k(K,K-v;\mathbb R)
 \cong\widetilde H_{k-1}(\operatorname{Lk}_K(v);\mathbb R).
 \label{eq:localhomology}
\end{equation}
Here $\widetilde H$ denotes reduced homology. Removing $v$ from each incident simplex lowers its dimension by one, which accounts for the degree shift (Supporting Information, Section~S2.1).

For example, the zinc vertex in \autoref{fig:calculation}b has four neighbors and lies in no triangle. Its link consists of four isolated vertices. Equation~\eqref{eq:localhomology} therefore gives $4-1=3$ zero eigenvalues for $\overline L_{1,v}$. The full neighborhood has no cycles, so its edge Laplacian $L_1$ has no zero eigenvalues (\autoref{fig:calculation}d).

\begin{figure}[!htbp]
\centering
\includegraphics[width=\linewidth]{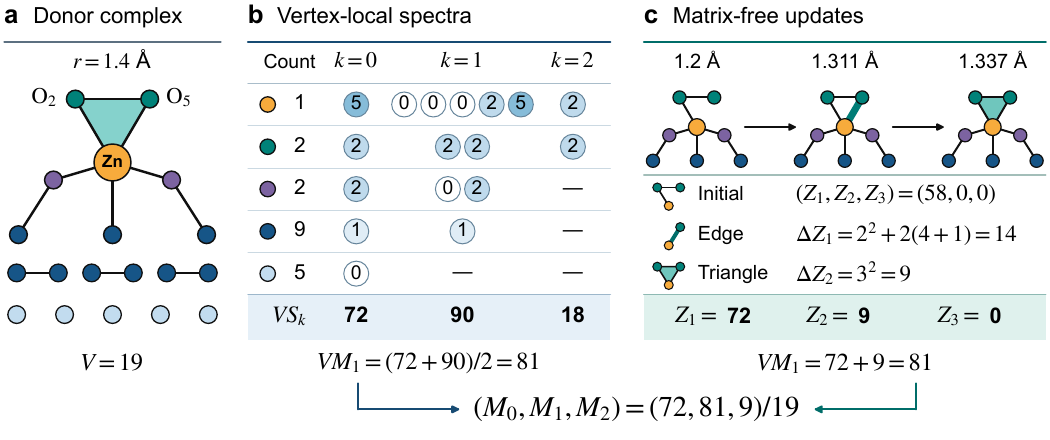}
\caption{\textbf{Exact reconstruction and matrix-free evaluation of second moments.} \textbf{a} WIRMOB donor complex for zinc site~2 at $r=1.4\,\text{\normalfont\AA}$. Colors group vertices by their local spectra at this radius. \textbf{b} Each row lists spectra for one vertex in a group. A dash denotes an empty chain space. Weighting each sum of $\mu^2+\mu$ by its group size gives the totals $VS_k$ for \autoref{eq:reconstruction}. \textbf{c} The new edge and triangle give the increments in \autoref{eq:increment}. Both calculations give the same moments for the full 19-vertex neighborhood.}
\label{fig:reconstruct}
\end{figure}

The neighborhood moments use the spectra at all vertices. In degree zero, the sole eigenvalue of $\overline L_{0,v}$ is $d(v)$. To extend \autoref{eq:degree} to higher degrees, we sum $\mu^2+\mu$ over the eigenvalues $\mu$ of $\overline L_{k,v}$ and average over vertices to obtain
\[
 S_k=\frac{1}{V}\sum_{v}\operatorname{tr}\big(\overline L_{k,v}^{\,2}+\overline L_{k,v}\big).
\]
The linear term accounts for the facet opposite $v$, which drops out of the restricted boundary. Each $j$-simplex contributes $j^2+j$ at each of its $j+1$ vertices, while a pair sharing a facet contributes twice at each of its $j$ common vertices. Thus $VS_k=kZ_k+(k+1)Z_{k+1}$. Combining this identity with \autoref{eq:counts} gives the reconstruction formulas
\begin{equation}
 M_0=S_0,\qquad M_1=\frac{S_0+S_1}{2},\qquad
 M_2=\frac{2S_2+S_1-S_0}{6}.
 \label{eq:reconstruction}
\end{equation}
These identities hold for each cloud before pooling. Theorem~S5 extends reconstruction to all degrees on finite simplicial complexes with at least one vertex, using unweighted Laplacians in orthonormal simplex bases. We verified it on alpha and Vietoris--Rips complexes (Section~S2.3). Figure~\ref{fig:reconstruct} compares reconstruction with direct counting for the zinc site in \autoref{fig:calculation}.

\subsection{Computation and aggregation of spectral moments}
\label{sec:aggregation}

\textbf{Incidence updates.} We initialized $Z_1,Z_2,Z_3$ and all incidence counts to zero, then processed simplices in order of entry radius, with faces first at ties. A new $j$-simplex $\sigma$ forms one pair with each of the $d_j^{\mathrm{old}}(\tau)$ earlier $j$-simplices incident to a facet $\tau\prec\sigma$. Since $f_j$ increases by one, \autoref{eq:counts} gives
\begin{equation}
 \Delta Z_j=(j+1)^2+2\sum_{\tau\prec\sigma}d_j^{\mathrm{old}}(\tau),
 \qquad j=1,2,3.
 \label{eq:increment}
\end{equation}
We incremented the count at each facet by one. We accumulated the updates through each sampled radius and used \autoref{eq:counts} to obtain the moments. This single pass avoids matrix assembly and diagonalization.

In three dimensions an update visits at most four facets. Given the vertex count and indexed facets, a direct sweep over the incidences and sampled radii takes $O(I+R)$ time after sorting, where $I$ counts simplex--facet incidences and $R$ counts sampled radii.

For the four donor clouds of WIRMOB, computing all 480 traces from the sorted filtrations took a median of 1.58~ms by incidence updates and 61.82~ms by dense eigendecomposition (Table~S12). These timings exclude triangulation and pooling.

We also timed 30 neighborhoods from 30 MOFs (Table~S13). For the five clouds with 240 vertices, the median time to evaluate 120 traces from an indexed filtration was 0.526~ms by incidence updates, 0.817~ms by recounting at each radius, and 71.35~ms by assembling sparse Laplacians and summing their squared entries. Filtration construction and indexing took longer than the incidence updates.

Between the two sampled radii in \autoref{fig:calculation}e, the $\mathrm{Zn}$--$\mathrm{O}_5$ edge first closes a three-edge cycle through $\mathrm{O}_2$. The triangle then fills this cycle. Its three boundary edges give $L_2=B_2^{\mathsf{T}}B_2=[3]$, so $M_2$ rises from zero to $3^2/19=9/19$.

The new edge forms four pairs at zinc and one at $\mathrm{O}_5$ (\autoref{fig:reconstruct}c). Equation~\eqref{eq:increment} gives $\Delta Z_1=2^2+2(4+1)=14$, raising $Z_1$ from 58 to 72. The first triangle shares no edge with an earlier triangle, so $\Delta Z_2=3^2=9$. With $Z_3=0$, the moments at $1.4\,\text{\normalfont\AA}$ are
\[
 (M_0,M_1,M_2)=\frac{1}{19}(72,81,9).
\]

\begin{samepage}
The vertex-local spectra in \autoref{fig:reconstruct}b give the same result. At each vertex of the triangle, the restricted boundary retains two of its edges. The only eigenvalue of $\overline L_{2,v}$ there is 2, so $19S_2=3(2^2+2)=18$. Substituting this value along with $19S_0=72$ and $19S_1=90$ into \autoref{eq:reconstruction} recovers all three moments. Across the four donor clouds of WIRMOB and 40 radii, the reconstructed traces agreed with the integer counts to within $5\times10^{-13}$ in all 480 cases (Table~S6).
\par
\end{samepage}

\begin{samepage}
\textbf{Pooling across environments.} To capture variation among metal environments, we summarized the lower and upper halves of the moment distribution separately. Let $x_{(1)}\le\cdots\le x_{(m)}$ be the ordered values of $M_k(r)$ across distinct environments in one framework and channel. For $m>1$, the type~7 quantile function $p\mapsto Q_p$ linearly interpolates the points $((i-1)/(m-1),x_{(i)})$~\cite{hyndman1996}. For $m=1$, we set $Q_p=x_{(1)}$ (Supporting Information, Section~S1.3).
\par
\end{samepage}

Using one constant per half of the rank interval gives the integrated absolute error
\[
 E(a,b)=\int_0^{1/2} |Q_p-a|\,dp+\int_{1/2}^1 |Q_p-b|\,dp.
\]
Since $Q_p$ is nondecreasing, its value at the midpoint of each interval is a median on that interval. Moving the constant away from this median by $\delta>0$ increases the pointwise error by $\delta$ on at least half the interval and can reduce it by at most $\delta$ elsewhere. Thus the two quartiles $a=Q_{1/4}$ and $b=Q_{3/4}$ minimize $E$.

At $1.4\,\text{\normalfont\AA}$, the ordered donor values of $M_2$ in WIRMOB are $0,0,0,9/19$. Linear interpolation gives $Q_{1/4}=0$ and $Q_{3/4}=9/76$. Adding the 720 local features to ERPH gives 7,470 inputs.

For a fixed cloud, increasing $r$ can only add simplices and pairs in \autoref{eq:counts}. Both quartile curves therefore remain nondecreasing even when environments exchange ranks. Consider two collections of clouds paired so that corresponding clouds have the same final complex and each simplex enters at radii differing by at most $\varepsilon$. For either quartile, let $F$ and $G$ denote the two curves for a given channel and degree. Then
\begin{equation}
 F(r-\varepsilon)\le G(r)\le F(r+\varepsilon),\qquad r\ge0,
 \label{eq:stability}
\end{equation}
where $F$ is zero at negative radii. This bound controls horizontal shifts in the curves. It assumes that cloud membership and the final triangulation remain unchanged (Supporting Information, Proposition~S6).

A small shift can still affect a sampled feature. If the first donor triangle in \autoref{fig:calculation}e entered just after $1.4\,\text{\normalfont\AA}$ instead of at $1.337\,\text{\normalfont\AA}$, with all other entry radii unchanged, the upper quartile of $M_2$ at $1.4\,\text{\normalfont\AA}$ would fall from $9/76$ to zero.

\subsection{Model training and evaluation}
\label{sec:regression}

For each task, ERPH and LSM shared ten random training, validation and test splits (approximately $80{:}10{:}10$). We used training data alone to standardize features and responses and to fit squared-error GBDT models~\cite{friedman2001,pedregosa2011} (Supporting Information, Sections~S1.1 and S5).

We restored predictions to physical units and averaged test $R^2$, MAE and RMSE over ten matched model seeds per split, then over splits. Figure~\ref{fig:performance}c compares split means. Each task has equal weight in the overall mean. Published scores use each study's own test sets.

\section{Discussion}
\label{sec:discussion}

\paragraph{Structural information encoded by second spectral moments.}
The two zinc environments in \autoref{fig:example} have identical Betti numbers but differ in the connectivity of their surrounding oxygen atoms. These differences are captured by second spectral moments. Note that edges in the simplicial complexes represent geometric proximity rather than necessarily chemical bonds. The spectral moments thus describe the spatial arrangement of atoms at different filtration radii. In a second zinc framework, VEBHUG, two donor environments have the same simplex counts and Betti numbers at all 40 sampled radii. At least one second moment differs at 27 radii (Supporting Information, Section~S2.3).

Betti numbers can also distinguish simplicial complexes with identical second spectral moments. For example, a six-cycle and two disjoint unfilled three-cycles have the same moments $(6,6,0)$ and the same vertex degree of two, but their Betti vectors are $(1,1,0)$ and $(2,2,0)$, respectively (Supporting Information, Section~S2.2). Their vertex-local spectra agree in every degree, but the third moments of the two neighborhood Laplacians $L_0$ are 20 and 18 per vertex, respectively. Thus the exact reconstruction in \autoref{eq:reconstruction} does not extend to all higher moments. These examples illustrate the complementary information in spectral moments and Betti numbers. Although replacing first moments with second moments gave only small improvements in the four adsorption tasks, second moments capture incidence patterns that simplex counts alone cannot resolve.

\paragraph{Aggregation of local spectral information.}
For protein--ligand binding affinity prediction, Liu et~al.~\cite{liu2026localsheaf} pooled local sheaf spectral statistics across atoms at each distance threshold. In MOFs, we pool spectral moments across distinct metal-centered environments at each filtration radius. Since the number of environments varies among MOFs, we use quartiles to obtain a fixed-length feature vector. Of the 16,785 framework--channel pairs, 4,706 contain one distinct environment and 4,700 contain two. For approximately 56\% of the pairs, the quartiles therefore recover all distinct moment values at each filtration radius (Supporting Information, Section~S1.3).

This aggregation, however, does not explicitly retain site identities or multiplicities. For an individual environment, the identity $M_1-M_0=Z_2/V$ isolates the triangle contribution. The same identity does not generally hold after quartile aggregation, since the ordering of environments may differ between $M_0$ and $M_1$. Aggregation schemes that account for site multiplicities or preserve relationships between moments of different orders and Laplacian degrees are worth investigating.

\paragraph{Gas adsorption and transport.}
The improvement obtained by adding LSM to ERPH was considerably larger for adsorption than for self-diffusion. One possible explanation is that gas adsorption depends in part on local guest--framework interactions, whereas self-diffusion also depends on pore connectivity, pore constrictions, and transport pathways. The latter may extend well beyond the metal-centered neighborhoods considered in this study. Combining LSM with pore-network descriptors may therefore be useful for predicting diffusion properties.

Our experiments do not separate the effects of local geometry, chemical composition, and framework family. Adding LSM also increases the number of candidate features at each node of the GBDT models from 82 to 86 under the square-root rule. The improvements in prediction accuracy cannot therefore be attributed exclusively to the structural information encoded by LSM, nor do they establish a physical mechanism linking local spectral moments to adsorption or diffusion.

\paragraph{Limitations and generalizability.}
We trained and evaluated our models on simulated gas properties. Of 407,700 LSM test predictions, seven were negative. All seven concerned $\mathrm{N}_2$ self-diffusion at 1~bar in MORZID. We retained these predictions in the error estimates. Negative values can complicate screening for low diffusivity.

We checked for overlap between training and test sets without refitting the models (Table~S10). Two entries for the same gadolinium carboxylate framework (XEGJIE and XEGJIE02) have identical ERPH and local features. Excluding either entry when its counterpart was in training changed the mean LSM test $R^2$ by at most $5.6\times10^{-5}$ for any task.

We also excluded test entries whose six-letter CSD refcode prefix appeared in training. Mean test $R^2$ was 0.7893 for ERPH and 0.8078 for LSM. Different prefixes can mask structural similarities, and test sets overlap across splits. Family-based splits and independent datasets would allow a more rigorous assessment of generalization.

\par\goodbreak
\begin{samepage}
\section{Conclusion}
\label{sec:conclusion}

We developed a local spectral moments (LSM) method to characterize metal-centered atomic environments in metal--organic frameworks. We proved that the second spectral moment of a degree-$k$ neighborhood Laplacian can be reconstructed exactly from the vertex-local Laplacian spectra in degrees zero through $k$ at all vertices. We also derived a matrix-free algorithm that computes the same moments in one pass through the ordered filtration. Each new simplex contributes an increment determined by the incidence counts at its facets, eliminating the need to construct Laplacian matrices or perform eigenvalue decompositions.

Second spectral moments capture differences in local atomic structures that may not be distinguished by Betti numbers or simplex counts. Combining LSM with element-resolved persistent homology allows us to account for both local atomic environments and framework-scale topology. The resulting models achieved a mean test $R^2$ of 0.825 across eight gas adsorption and self-diffusion prediction tasks. On matched data splits, adding LSM improved the prediction of adsorption properties more substantially than that of self-diffusion properties. 

The same spectral moments could also help characterize local environments in other molecular and material systems. For example, the reconstruction and incidence updates apply to finite simplicial complexes built around a functional group in a molecule or a defect in a crystal. Predictive performance beyond MOFs remains to be tested.
\par
\end{samepage}

\section*{Supporting Information}

The Supporting Information describes the MOF datasets and feature construction, presents mathematical proofs and numerical checks, and reports model comparisons, prediction errors, and sensitivity analyses. It also reports computational costs, random seeds, and model training settings.

\par\goodbreak
\begin{samepage}
\section*{Data Availability Statement}

The MOF structures come from the all-solvent-removed subset of CoRE MOF 2019~\cite{chung2019}. Orhan et~al.~\cite{orhan2022} provide the simulated $\mathrm{N}_2$ and $\mathrm{O}_2$ adsorption and self-diffusion data in the 2STD directory of their MOF-O2N2 repository.\par
\end{samepage}

\par\goodbreak
\begin{samepage}
\section*{Acknowledgments}
This work was supported in part by the Natural Science Foundation of China (NSFC Grant No.\ 12401080), the Science and Technology Research Program of Chongqing Municipal Education Commission (Grant No. KJQN202601151), the Scientific Research Foundation of Chongqing University of Technology, and the Start-up Grant of the University of North Carolina at Charlotte.\par
\end{samepage}

\section*{Declaration of AI use}

During the preparation of this manuscript, the authors used ChatGPT and Codex (OpenAI) to assist with language editing and code development, respectively. All AI-assisted text and code were reviewed and verified by the authors, who take full responsibility for the final manuscript.

\clearpage
\newgeometry{left=1in,top=1in,textwidth=452.9679pt,textheight=700.50687pt}
\setlength{\paperwidth}{210mm}
\setlength{\paperheight}{297mm}
\pdfpagewidth=\paperwidth
\pdfpageheight=\paperheight
\captionsetup{skip=5pt}
\setcounter{section}{0}
\setcounter{equation}{0}
\setcounter{table}{0}
\setcounter{figure}{0}
\setcounter{page}{1}
\renewcommand{\theHsection}{si.\arabic{section}}
\renewcommand{\theHequation}{si.\arabic{equation}}
\renewcommand{\theHfigure}{si.\arabic{figure}}
\renewcommand{\theHtable}{si.\arabic{table}}
\pdfbookmark[0]{Supporting Information}{si}
\renewcommand{\thesection}{S\arabic{section}}
\renewcommand{\theequation}{S\arabic{equation}}
\renewcommand{\thetable}{S\arabic{table}}
\renewcommand{\thefigure}{S\arabic{figure}}
\renewcommand{\thepage}{S\arabic{page}}
\renewcommand{\arraystretch}{1.10}
\setlength{\parindent}{0pt}
\setlength{\parskip}{4pt}
\setlength{\intextsep}{8pt plus 2pt minus 2pt}
\setlength{\tabcolsep}{3pt}
\setlength{\emergencystretch}{1.5em}
\setcounter{tocdepth}{1}
\makeatletter
\renewcommand*\l@section[2]{\addvspace{3pt}\@dottedtocline{1}{0em}{2.7em}{\bfseries #1}{#2}}
\renewcommand*\@pnumwidth{2.4em}
\makeatother
\raggedbottom

\begin{center}
\vspace*{4mm}
{\Large\bfseries Supporting Information\par}
\vspace{8pt}
{\LARGE Local spectral moments for gas adsorption and diffusion in metal--organic frameworks\par}
\vspace{14pt}
{\large Hongsong Feng$^1$, Wanying Bi$^{2,3}$, Xiugui Liu$^4$, and Jian Liu$^{2,3,*}$\par}
\vspace{5pt}
{\small
$^1$ Department of Mathematics and Statistics, University of North Carolina at Charlotte,\\
Charlotte, NC 28223, USA\\[4pt]
$^2$ Mathematical Science Research Center, Chongqing University of Technology,\\
Chongqing 400054, P. R. China\\[4pt]
$^3$ School of Mathematical Sciences, Chongqing University of Technology,\\ Chongqing 400054, P. R. China\\[4pt] $^4$ School of Mathematical Sciences, Nankai University, Tianjin 300071, China\\[5pt]
$^*$ Corresponding author\quad\href{mailto:liujian@cqut.edu.cn}{liujian@cqut.edu.cn}\par}
\end{center}
\vspace{1mm}
\begingroup
\setlength{\parskip}{0pt}
\addtocontents{toc}{\protect\setcounter{tocdepth}{1}}
\tableofcontents
\endgroup

\bigskip
\textbf{Models.} The local spectral moments (LSM) model combines 6,750 element-resolved persistent homology (ERPH) features (Section~\ref{si-sec:erph}) with 720 metal-centered spectral moment features. We also evaluated each set of features separately.

\textbf{Tasks.} For nitrogen (\Ntwo) and oxygen (\Otwo), we predict the Henry constant (\KH), finite-pressure uptake ($U$), and self-diffusivity at 1~bar (\Db) and infinite dilution (\Di). Each task has its own model and set of labeled frameworks.

\textbf{Comparisons.} Section~\ref{si-sec:data} reports published scores on each study's test sets. Section~\ref{si-sec:results} compares all three models on matched splits. Overall means weight all eight tasks equally.

\clearpage
\section{Datasets and Feature Construction}\label{si-sec:datasets}
\subsection{Gas Properties and Published Benchmarks}\label{si-sec:data}

For the eight tasks studied previously~\cite{si-chen2025,si-khaemba2026}, we matched the filtered 2STD data of Orhan et~al.~\cite{si-orhan2022} to solvent-removed CoRE MOF 2019 structures~\cite{si-chung2019} by reference code, retaining 40,716 values for 5,595 MOFs. Tables~\ref{si-tab:sets}--\ref{si-tab:published} and Fig.~\ref{si-fig:targets} give split sizes, target distributions and published scores. The 2STD files do not specify the temperature or pressure for uptake.

\textbf{Units.} Targets and errors are in $10^{-7}\,\mathrm{mol\,kg^{-1}\,Pa^{-1}}$ for \KH, $10^{-2}\,\mathrm{mol\,kg^{-1}}$ for $U$, and $10^{-5}\,\mathrm{cm^2\,s^{-1}}$ for both self-diffusivities.

\subsection{Framework-Scale ERPH}\label{si-sec:erph}

ERPH tracks connectivity across radii in different groups of atoms~\cite{si-chen2025}. The baseline and LSM use the same 6,750 ERPH features.

\textbf{Periodic expansion.} We wrap fractional coordinates into the unit cell $[0,1)^3$ and replicate the cell along each lattice vector $a_i$~\cite{si-chen2025,si-khaemba2026}. With lengths in angstroms, the number of copies along direction $i$ is
\[
 n_i=\max\!\left\{1,\operatorname{round}\!\left(\frac{64}{\|a_i\|}\right)\right\},
 \qquad i=1,2,3.
\]
We construct one alpha filtration for each of eight element groups and one for the entire supercell, which includes neighbors across cell boundaries (Table~\ref{si-tab:element_categories}).

\begin{table}[H]
\tabstyle
\caption{\textbf{The nine ERPH point clouds.} The first two groups supply the metal anchors in Section~\ref{si-sec:clouds}. The last column counts atoms in the WIRMOB supercell in Fig.~1 of the article.}
\label{si-tab:element_categories}
\renewcommand{\arraystretch}{1.10}
\begin{tabular*}{\linewidth}{@{\extracolsep{\fill}}l >{\raggedright\arraybackslash}p{.25\linewidth} >{\raggedright\arraybackslash}p{.48\linewidth} r@{}}
\toprule
Cloud & Element group & Included elements & WIRMOB \\
\midrule
$C_m^{(1)}$ & Main-group metals
& Li, Na, K, Rb, Cs, Fr, Be, Mg, Ca, Sr, Ba, Ra, Al, Ga, In, Tl, Sn, Pb, Bi & 0 \\
$C_m^{(2)}$ & Transition and inner-transition metals
& Sc, Ti, V, Cr, Mn, Fe, Co, Ni, Cu, Zn, Y, Zr, Nb, Mo, Tc, Ru, Rh, Pd, Ag, Cd, Hf, Ta, W, Re, Os, Ir, Pt, Au, Hg, Rf, Db, Sg, Bh, Hs, Mt, Ds, Rg, Cn, La, Ce, Pr, Nd, Pm, Sm, Eu, Gd, Tb, Dy, Ho, Er, Tm, Yb, Lu, Ac, Th, Pa, U, Np, Pu, Am, Cm, Bk, Cf, Es, Fm, Md, No, Lr & 216 \\
$C_n$ & Metalloids & B, Si, Ge, As, Sb, Te, Po & 0 \\
$C_o$ & Halogens & F, Cl, Br, I, At & 0 \\
$C_p$ & Hydrogen & H & 5,184 \\
$C_q$ & Carbon & C & 8,100 \\
$C_r$ & Nitrogen and phosphorus & N, P & 0 \\
$C_s$ & Oxygen, sulfur, and selenium & O, S, Se & 1,026 \\
\midrule
$C_{\Omega}$ & Complete structure & All atoms & 14,526 \\
\bottomrule
\end{tabular*}
\end{table}

\textbf{Betti curves.} For the alpha filtration~\cite{si-edelsbrunner1994} in Section~3.1 of the article, the Betti numbers
\[
 \beta_k(r)=\dim_{\mathbb F_{11}} H_k(K_r(P);\mathbb F_{11}),\qquad k=0,1,2,
\]
count connected components, independent loops, and cavities. We sample at $r_j=0.1j\,\angstrom$ for $j=0,\ldots,249$, with zeros for empty clouds. Concatenating curves in table order, with radius varying fastest within each degree, gives $9\times3\times250=6{,}750$ features.

\begingroup
\setlength{\intextsep}{8pt}
\renewcommand{\arraystretch}{1.25}
\begin{table}[H]
\tabstyle
\caption{\textbf{Framework counts.} Each task uses the same set sizes across ten random splits.}
\label{si-tab:sets}
\footnotesize
\begin{tabular*}{\linewidth}{@{\extracolsep{\fill}}lrrrrrrrr@{}}
\toprule
 & \multicolumn{4}{c}{\Ntwo} & \multicolumn{4}{c}{\Otwo} \\
\cmidrule(lr){2-5}\cmidrule(l){6-9}
Target & $n$ & Train & Validation & Test & $n$ & Train & Validation & Test\\
\midrule
Henry constant & 4,745 & 3,796 & 474 & 475 & 5,031 & 4,024 & 503 & 504 \\
Uptake & 5,126 & 4,100 & 513 & 513 & 5,253 & 4,202 & 525 & 526 \\
Self-diffusion, 1 bar & 5,061 & 4,048 & 506 & 507 & 5,221 & 4,176 & 522 & 523 \\
Self-diffusion, infinite dilution & 5,187 & 4,149 & 519 & 519 & 5,092 & 4,073 & 509 & 510 \\
\bottomrule
\end{tabular*}
\end{table}

\begin{table}[H]
\tabstyle
\caption{\textbf{Targets and test coverage.} We report the published sample size $n_{\rm pub}$~\cite{si-chen2025}, our size $n$ and the number tested at least once. Statistics use all $n$ values. SD is the sample standard deviation.}
\label{si-tab:targets}
\footnotesize\setlength{\tabcolsep}{1.8pt}
\begin{tabular*}{\linewidth}{@{\extracolsep{\fill}}lrrrrrrrrrr@{}}
\toprule
Task & $n_{\rm pub}$ & $n$ & Tested & Min & $Q_1$ & Median & $Q_3$ & Max & Mean & SD \\
\midrule
$K_{\mathrm{H}}$ (N$_2$) & 4,744 & 4,745 & 3,091 & 0.87 & 21.43 & 33.85 & 45.03 & 78.93 & 34.25 & 16.36 \\
$K_{\mathrm{H}}$ (O$_2$) & 5,036 & 5,031 & 3,295 & 0.89 & 21.88 & 35.77 & 48.14 & 97.88 & 36.65 & 18.73 \\
$U$ (N$_2$) & 5,132 & 5,126 & 3,368 & 0.85 & 21.18 & 33.38 & 44.48 & 97.71 & 33.97 & 16.26 \\
$U$ (O$_2$) & 5,241 & 5,253 & 3,406 & 0.86 & 21.79 & 34.77 & 46.73 & 111.37 & 35.73 & 17.91 \\
\midrule
$D_{1\,\mathrm{bar}}$ (N$_2$) & 5,056 & 5,061 & 3,309 & 0.03 & 6.05 & 11.75 & 20.36 & 49.82 & 14.22 & 10.29 \\
$D_{1\,\mathrm{bar}}$ (O$_2$) & 5,223 & 5,221 & 3,396 & 0.32 & 7.23 & 12.68 & 21.04 & 59.58 & 15.35 & 10.56 \\
$D_\infty$ (N$_2$) & 5,192 & 5,187 & 3,411 & 0.04 & 7.20 & 13.42 & 22.39 & 59.70 & 16.10 & 11.47 \\
$D_\infty$ (O$_2$) & 5,097 & 5,092 & 3,289 & 0.32 & 8.13 & 13.53 & 21.44 & 49.89 & 15.69 & 9.89 \\
\bottomrule
\end{tabular*}
\end{table}

\begin{figure}[H]
\centering
\includegraphics[width=\linewidth]{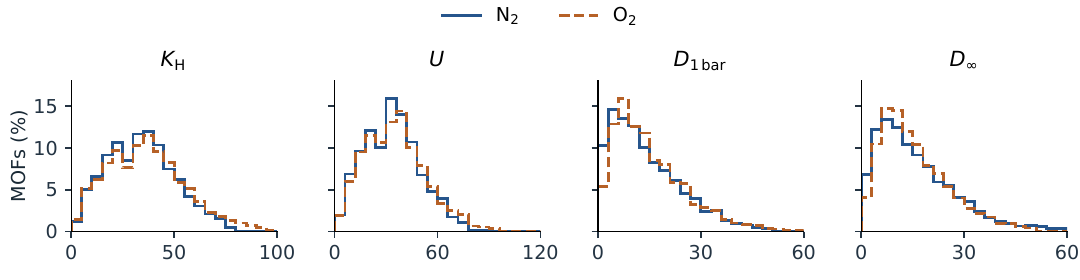}
\caption{\textbf{Simulated gas properties.} Each panel uses 20 equal-width bins shared by both gases. Heights give percentages of all labeled frameworks for each gas and property.}
\label{si-fig:targets}
\end{figure}

\begin{table}[H]
\tabstyle
\caption{\textbf{Published test $R^2$.} Each mean uses all eight scores at the precision shown.}
\label{si-tab:published}
\footnotesize
\begin{tabular*}{\linewidth}{@{\extracolsep{\fill}}lrrrrrrrrr@{}}
\toprule
Model & $K_{\mathrm{H}}^{\mathrm{N}_2}$ & $K_{\mathrm{H}}^{\mathrm{O}_2}$ & $U^{\mathrm{N}_2}$ & $U^{\mathrm{O}_2}$ & $D_{1\,\mathrm{bar}}^{\mathrm{N}_2}$ & $D_{1\,\mathrm{bar}}^{\mathrm{O}_2}$ & $D_\infty^{\mathrm{N}_2}$ & $D_\infty^{\mathrm{O}_2}$ & Mean \\
\midrule
Source & 0.70 & 0.74 & 0.71 & 0.74 & 0.76 & 0.74 & 0.76 & 0.78 & 0.741 \\
Scratch & 0.803 & 0.845 & 0.823 & 0.852 & 0.765 & 0.709 & 0.775 & 0.749 & 0.790 \\
ERPH & 0.80 & 0.83 & 0.79 & 0.85 & 0.80 & 0.82 & 0.80 & 0.79 & 0.810 \\
ITT & 0.816 & 0.860 & 0.832 & 0.868 & 0.812 & 0.763 & 0.818 & 0.786 & 0.819 \\
\bottomrule
\end{tabular*}
\end{table}
\endgroup

In Table~\ref{si-tab:published}, Source follows Table~1 of Chen et al.~\cite{si-chen2026}, including 0.74 and 0.78 for \Otwo{} self-diffusion at 1~bar and infinite dilution, respectively. Their Table~S6 gives the interaction topological transformer scores for training from scratch (Scratch) and fine-tuning after pretraining (ITT). ERPH uses the 10\% test results in Table~2 of Chen et al.~\cite{si-chen2025}. The test sets differ across studies.

\subsection{Metal-Centered Local Environments}\label{si-sec:clouds}

Section~3.1 of the article describes the periodic neighborhoods and the equivalence rule used to select representatives. The median cell has eight metal sites and 735 cells contain more than one metal element. Zinc and copper occur in 1,116 and 1,082 frameworks, respectively. The accompanying data give framework and site counts for all 56 elements.

Table~\ref{si-tab:clouds} reports the sizes of the representative clouds. The median number of vertices ranges from 47 in the potential-donor channel to 146 in the heavy-atom channel. Of the 195 clouds containing only the anchor, 165 occur in the carbon channel and 30 in the potential-donor channel.

\begin{table}[H]
\tabstyle
\caption{\textbf{Cloud sizes and class counts.} The six distribution columns summarize the number $V$ of vertices, including the anchor. The next column counts clouds containing only the anchor. The last two count framework--channel pairs with $m=1$ or $m=2$ distinct environments.}
\label{si-tab:clouds}
\footnotesize
\begin{tabular*}{\linewidth}{@{\extracolsep{\fill}}lrrrrrrrrrr@{}}
\toprule
Channel & Clouds & Min & $Q_1$ & Median & $Q_3$ & $P_{95}$ & Max & $V{=}1$ & $m{=}1$ & $m{=}2$ \\
\midrule
Carbon & 20,025 & 1 & 61 & 82 & 107 & 140 & 222 & 165 & 1,620 & 1,573 \\
Donor & 20,040 & 1 & 34 & 47 & 66 & 119 & 229 & 30 & 1,585 & 1,590 \\
Heavy atoms & 22,223 & 27 & 117 & 146 & 174 & 214 & 300 & 0 & 1,501 & 1,537 \\
\midrule
All & 62,288 & 1 & 53 & 90 & 134 & 193 & 300 & 195 & 4,706 & 4,700 \\
\bottomrule
\end{tabular*}
\end{table}

\begin{figure}[H]
\centering
\includegraphics[width=\linewidth]{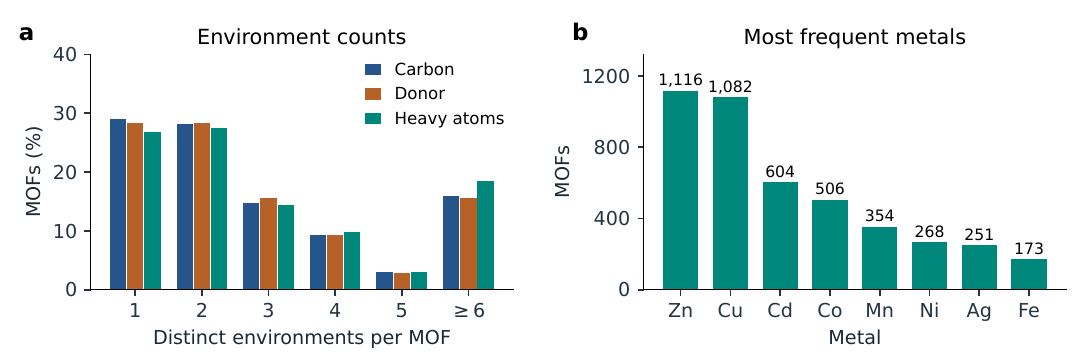}
\caption{\textbf{Local environments and metal composition.} \textbf{a} Each distribution counts one observation per framework in a channel. \textbf{b} A framework contributes once to each metal it contains. The eight most frequent metals are ranked by framework count.}
\label{si-fig:clouds}
\end{figure}

\textbf{Pooling.} For ordered values $x_{(1)}\le\cdots\le x_{(m)}$, let $h=(m-1)p$, $b=1+\lfloor h\rfloor$ and $w=h-\lfloor h\rfloor$. We use the type~7 sample quantile~\cite{si-hyndman1996}
\begin{equation}
 Q_p(x)=(1-w)x_{(b)}+w x_{(\min\{b+1,m\})},\qquad p\in\{1/4,3/4\}.
 \label{si-eq:quantile}
\end{equation}
For $m=2$, the two values are $(3Q_{1/4}-Q_{3/4})/2$ and $(3Q_{3/4}-Q_{1/4})/2$. Thus both quartiles together retain every ordered value at a given radius for 9,406 of 16,785 pairs ($m\le2$). For larger pools, different collections can yield the same quartiles.

\clearpage
\section{Mathematical Foundations and Numerical Verification}\label{si-sec:math}
\subsection{Neighborhood and Vertex-Local Laplacians}\label{si-sec:operators}

Fix one metal-centered cloud and one filtration radius. Let $K$ be the resulting alpha complex, with $K_j$ its set of $j$-simplices, $f_j=|K_j|$ and $V=f_0>0$. The arguments below apply to any finite simplicial complex with at least one vertex. We work over $\RR$, orient each simplex once and use the oriented simplices as an orthonormal basis. Write $B_j$ for the signed boundary matrix in degree $j$, with $B_0=0$ and missing chain spaces equal to zero.

\begin{definition}\label{si-def:local}
For $v\in K_0$, let $K-v$ consist of the simplices omitting $v$. The relative boundary $\vB_{j,v}$ on $C_*(K,K-v)$ retains the rows and columns of $B_j$ indexed by simplices containing $v$. The neighborhood and vertex-local Laplacians~\cite{si-horak2013,si-liu2026local} are
\begin{equation}
 L_k=B_k\T B_k+B_{k+1}B_{k+1}\T,\qquad
 \vL_{k,v}=\vB_{k,v}\T\vB_{k,v}+\vB_{k+1,v}\vB_{k+1,v}\T.
 \label{si-eq:lap}
\end{equation}
\end{definition}

Both operators use a single radius. A persistent Laplacian for $K_s\subseteq K_t$ can also use a restricted boundary at a later radius $t>s$~\cite{si-memoli2022}. In Eq.~\eqref{si-eq:lap} we restrict the boundaries before forming $\vL_{k,v}$. Taking a principal submatrix of $L_k$ generally gives a different operator.

\begin{proposition}\label{si-prop:hodge}
Both Laplacians in Eq.~\eqref{si-eq:lap} are positive semidefinite. Their nullities are $\beta_k(K;\RR)$ and $\beta_k(K,K-v;\RR)$, respectively. The positive eigenvalues of each operator are the squared positive singular values of its two boundary matrices, counted with multiplicity.
\end{proposition}
\begin{proof}
Let $\partial_j$ denote the boundary in either chain complex and $\mathcal L_k$ its Laplacian. For every $k$-chain $x$,
\[
 \langle\mathcal L_kx,x\rangle=\|\partial_k x\|^2+\|\partial_{k+1}\T x\|^2.
\]
Since $\partial_k\partial_{k+1}=0$, the images of $\partial_k\T$ and $\partial_{k+1}$ are orthogonal. Their common orthogonal complement $\ker\partial_k\cap\ker\partial_{k+1}\T$ is the kernel of $\mathcal L_k$ and contains a unique representative of each class in $\ker\partial_k/\im\partial_{k+1}$. On each image only the corresponding summand acts. The singular value decomposition gives the positive eigenvalues.
\end{proof}

\textbf{Vertex links.} To prove the link identity in Section~3.2 of the article, include the empty face in $\Lk_K(v)$ and orient each incident simplex with $v$ first. We identify the relative basis with the augmented link basis via
\begin{equation}
 \Phi_k:C_k(K,K-v;\RR)\longrightarrow\widetilde C_{k-1}(\Lk_K(v);\RR),
 \qquad [v,u_1,\ldots,u_k]\longmapsto[u_1,\ldots,u_k].
 \label{si-eq:link}
\end{equation}
In degree zero, $\Phi_0$ sends $[v]$ to the generator in degree $-1$. The face opposite $v$ vanishes in the quotient. Each remaining face has the opposite sign to its counterpart in the link boundary. The signs cancel in the Laplacians, so $\Phi_k$ intertwines the two operators. Proposition~\ref{si-prop:hodge} now identifies $\ker\vL_{k,v}$ with the reduced homology of the link in degree $k-1$. In particular, $\vL_{0,v}=[d(v)]$ has a one-dimensional kernel precisely when $v$ is isolated.

\textbf{Normalization.} For a neighborhood with $f_k>0$, symmetry of $L_k$ gives
\[
 M_k=\frac{\tr(L_k^2)}{V}=\frac{\|L_k\|_{\mathrm F}^2}{V}
    =\frac{f_k}{V}\left(\frac{1}{f_k}\sum_{i=1}^{f_k}\lambda_{k,i}^2\right).
\]
Relabeling vertices or reversing orientations conjugates $L_k$ by a signed permutation matrix and leaves $M_k$ unchanged. Taking disjoint copies multiplies both the trace and $V$ by the number of copies. We set $M_k=0$ on an empty $k$-chain space.

\subsection{Spectral Moments and Their Reconstruction}\label{si-sec:proofs}

For $j\ge1$, let $d_j(\tau)$ count the $j$-simplices containing a given $(j-1)$-face $\tau$. Write $P_j$ for the number of unordered pairs of distinct $j$-simplices sharing such a face. Each pair shares at most one facet. Consequently
\begin{equation}
 P_j=\sum_{\tau\in K_{j-1}}\binom{d_j(\tau)}{2},
 \qquad \sum_{\tau\in K_{j-1}}d_j(\tau)=(j+1)f_j.
 \label{si-eq:pairs}
\end{equation}

\begin{lemma}\label{si-lem:counts}
Set $Z_0=0$ and $Z_j=\tr((B_jB_j\T)^2)$ for $j\ge1$. The second moment per vertex $M_k=\tr(L_k^2)/V$ satisfies $VM_k=Z_k+Z_{k+1}$, where
\begin{equation}
 Z_j=\sum_{\tau\in K_{j-1}}d_j(\tau)^2+j(j+1)f_j
     =(j+1)^2 f_j+2P_j,\qquad j\ge1.
 \label{si-eq:z}
\end{equation}
\end{lemma}
\begin{proof}
The diagonal of $B_jB_j\T$ contains the counts $d_j(\tau)$. Two distinct facets lie in at most one common $j$-simplex, determined by the union of their vertices. Thus each nonzero off-diagonal entry has magnitude one. Each $j$-simplex contributes $j(j+1)$ ordered pairs of distinct facets. Summing the squared entries gives the first expression in Eq.~\eqref{si-eq:z}. The second follows from $d^2=d+2\binom d2$ and Eq.~\eqref{si-eq:pairs}.

Both mixed terms in $L_k^2$ vanish because $B_kB_{k+1}=0$. Cyclicity of the trace gives $\tr((B_k\T B_k)^2)=\tr((B_kB_k\T)^2)$, so the lower and upper contributions are $Z_k$ and $Z_{k+1}$, respectively.
\end{proof}

Let $m_{k,q}=V^{-1}\tr(L_k^q)$, with $L_k^0$ the identity on the $k$-chain space. Put $D_0=0$ and $D_j=(j+1)f_j$ for $j\ge1$. Each column of $B_j$ for $j\ge1$ has $j+1$ entries of magnitude one, giving $Vm_{k,0}=f_k$ and $Vm_{k,1}=D_k+D_{k+1}$. These orders depend only on simplex counts.

\begin{corollary}\label{si-cor:var}
For $j\ge1$ and $f_{j-1}>0$, let $\Var(d_j)$ be the population variance over all $(j-1)$-faces, including faces with no $j$-dimensional cofaces. Then
\begin{equation}
 Z_j=\frac{D_j^2}{f_{j-1}}+f_{j-1}\Var(d_j)+j(j+1)f_j.
 \label{si-eq:var}
\end{equation}
In particular, for vertex degrees $d(v)$ with mean $\overline d=2f_1/V$,
\begin{equation}
 M_0=\frac{1}{V}\sum_v\big(d(v)^2+d(v)\big)
     =\overline d^{\,2}+\overline d+\Var(d).
 \label{si-eq:degree}
\end{equation}
\end{corollary}
\begin{proof}
The mean incidence count is $D_j/f_{j-1}$. Expanding the variance in Eq.~\eqref{si-eq:var} recovers the sum of squares in Eq.~\eqref{si-eq:z}. For $j=1$, use $Z_1=VM_0$ and $\sum_v d(v)=2f_1$.
\end{proof}

If $f_{j-1}=0$ then $Z_j=0$ by Eq.~\eqref{si-eq:z}. At fixed simplex counts, only the variance terms can change.

We now recover the neighborhood moments from the spectra of the vertex-local Laplacians defined in Section~\ref{si-sec:operators}.

\begin{theorem}\label{si-thm:local}
For each $v\in K_0$ set $a_{0,v}=q_{0,v}=0$. For $\ell\ge0$ define
\begin{equation}
 a_{\ell+1,v}=\sum_{\mu\in\Spec(\vL_{\ell,v})}(\mu^2+\mu)-a_{\ell,v},
 \qquad q_{\ell+1,v}=\frac{a_{\ell+1,v}}{\ell+1},
 \label{si-eq:rec}
\end{equation}
counting eigenvalues with multiplicity. For every $k\ge0$, the neighborhood moment is
\begin{equation}
 M_k=\frac1V\sum_{v\in K_0}\big(q_{k,v}+q_{k+1,v}\big).
 \label{si-eq:localidentity}
\end{equation}
\end{theorem}
\begin{proof}
For $j\ge1$ set $A_{j,v}=\vB_{j,v}\vB_{j,v}\T$. By Proposition~\ref{si-prop:hodge}, the contribution of the upper term of $\vL_{\ell,v}$ to the sum in Eq.~\eqref{si-eq:rec} is $\tr(A_{\ell+1,v}^2+A_{\ell+1,v})$. The lower term contributes $\tr(A_{\ell,v}^2+A_{\ell,v})$ for $\ell>0$ and zero for $\ell=0$. Induction gives $a_{j,v}=\tr(A_{j,v}^2+A_{j,v})$.

Let $f_{j,v}$ count the $j$-simplices containing $v$. Each retains exactly $j$ facets in the relative boundary. Every coface of a retained facet contains $v$, so its incidence count is unchanged. Counting the squared diagonal entries, squared off-diagonal entries and linear trace as in Lemma~\ref{si-lem:counts} gives
\[
 a_{j,v}=\sum_{\substack{\tau\in K_{j-1}\\v\in\tau}}d_j(\tau)^2
         +j(j-1)f_{j,v}+j f_{j,v}.
\]
Summing over $v$ counts each facet $j$ times and each $j$-simplex $j+1$ times. Thus $\sum_v a_{j,v}=jZ_j$, and $\sum_v q_{j,v}=Z_j$ also holds for $j=0$. The identity $VM_k=Z_k+Z_{k+1}$ proves Eq.~\eqref{si-eq:localidentity}.
\end{proof}

For the three degrees used in LSM, put $S_\ell=V^{-1}\sum_v\tr(\vL_{\ell,v}^{\,2}+\vL_{\ell,v})$. Substituting $\ell=0,1,2$ in the recurrence yields
\begin{equation}
 M_0=S_0,\qquad M_1=\frac{S_0+S_1}{2},\qquad
 M_2=\frac{2S_2+S_1-S_0}{6}.
 \label{si-eq:explicit}
\end{equation}
These identities hold separately for each cloud, before pooling over distinct environments.

\begin{proposition}\label{si-prop:stability}
For fixed clouds, the curves $M_k(r)$ and their pointwise quartiles are nondecreasing. Suppose two collections admit a pairing of clouds with identical final complexes under a fixed vertex correspondence and simplex entry radii differing by at most $\varepsilon$. For a fixed channel and degree, the two quantile curves $F_p,G_p$, extended by zero to negative radii, satisfy
\begin{equation}
 F_p(r-\varepsilon)\le G_p(r)\le F_p(r+\varepsilon),\qquad r\ge0.
 \label{si-eq:interleave}
\end{equation}
\end{proposition}
\begin{proof}
Adding a $j$-simplex increases $f_j$ and cannot decrease $P_j$. With $V$ fixed, Lemma~\ref{si-lem:counts} gives monotonicity. The entry times imply $K_{r-\varepsilon}\subseteq K'_r\subseteq K_{r+\varepsilon}$ when $r\ge\varepsilon$. For $r<\varepsilon$, the upper inclusion still holds and nonnegativity gives the lower bound. The bounds pass to the quantiles because Eq.~\eqref{si-eq:quantile} is a convex combination of coordinatewise nondecreasing order statistics.
\end{proof}

At a fixed radius let $\delta=\|x-y\|_\infty$ for paired vectors of moments. Applying $Q_p$ to $x-\delta\mathbf 1\le y\le x+\delta\mathbf 1$ gives $|Q_p(x)-Q_p(y)|\le\delta$ by translation equivariance. This holds for every interpolated quantile in Eq.~\eqref{si-eq:quantile}. Equation~\eqref{si-eq:interleave} does not cover changes in cloud membership, equivalence classes or the final triangulation.

Two examples illustrate what the moments capture. The path and the star on four vertices both have three edges and Betti vector $(1,0,0)$. Their degree sequences are $(1,1,2,2)$ and $(1,1,1,3)$. The sums of squared degrees are 10 and 12, respectively. Adding the common degree sum of six and dividing by four gives $M_0=4$ for the path and $M_0=9/2$ for the star.

Conversely, consider a six-cycle and two disjoint three-cycles as one-dimensional complexes, with no filled triangles. Every vertex has degree two, so $M_0=6$. Since $Z_2=Z_3=0$, both graphs have $(M_0,M_1,M_2)=(6,6,0)$. Their Betti vectors are $(1,1,0)$ and $(2,2,0)$, respectively. The three second moments alone cannot determine connectivity or cycle rank.

The same example sets a limit on reconstruction. At every vertex the two incident edges can be oriented outwards, giving $\vB_{1,v}=(-1,-1)$. Both graphs have vertex-local spectra $\{2\}$ in degree zero and $\{0,2\}$ in degree one, with higher chain spaces empty. Their neighborhood spectra in degree zero are $\{0,1,1,3,3,4\}$ and $\{0,0,3,3,3,3\}$. Thus for every integer $q\ge3$,
\[
 m_{0,q}(C_6)-m_{0,q}(C_3\sqcup C_3)
 =\frac{4^q+2-2\cdot3^q}{6}>0.
\]
The inequality follows from $(4/3)^3>2$. At order three, the respective moments are 20 and 18.

For a single representative, Lemma~\ref{si-lem:counts} gives $Z_1/V=M_0$, $Z_2/V=M_1-M_0$ and $Z_3/V=M_2-M_1+M_0$. The last identity isolates the tetrahedral contribution. Representatives can change rank between degrees, so subtracting quartiles of $M_1$ and $M_0$ need not give the corresponding quartile of $Z_2/V$.

\subsection{Numerical Verification of the Trace Identities}\label{si-sec:trace}

\textbf{Two zinc environments.} At $r=6.6\,\angstrom$, the two donor complexes of WIRMOB in Fig.~2 of the article have $(f_0,f_1,f_2,f_3)=(19,79,104,43)$. The sums of squared incidence counts in degrees $j=1,2,3$ are $(1368,1362,312)$ at site 1 and $(1416,1400,316)$ at site 2. Subtracting $(D_1,D_2,D_3)=(158,312,172)$ and dividing by two gives
\[
 (P_1,P_2,P_3)^{(1)}=(605,525,70),\qquad
 (P_1,P_2,P_3)^{(2)}=(629,544,72).
\]
From Eq.~\eqref{si-eq:z} the three moments per vertex are
\[
 \mathbf M^{(1)}=\frac{1}{19}(1526,3512,2814),\qquad
 \mathbf M^{(2)}=\frac{1}{19}(1574,3598,2856).
\]
The two degree sums agree, so the increase in variance is $(1416-1368)/19=48/19$.

\textbf{Spectral and incidence calculations.} We checked the traces for all four donor environments at 40 radii in degrees zero through two. Table~\ref{si-tab:traces} compares five calculations, including the reconstruction in Eq.~\eqref{si-eq:explicit} multiplied by $V$ and the incidence updates in Section~\ref{si-sec:compute}. We also counted unordered pairs directly by intersecting the vertex sets of distinct simplices of the same dimension.

\begin{table}[H]
\tabstyle
\caption{\textbf{Maximum absolute discrepancy from the stored integer $\tr(L_k^2)$.} Each column covers 160 matrices before division by $V$. The eigenvalue calculations used double precision.}
\label{si-tab:traces}
\begin{tabular*}{\linewidth}{@{\extracolsep{\fill}}lrrr@{}}
\toprule
Computation & $k=0$ & $k=1$ & $k=2$ \\
\midrule
Direct product $\mathrm{tr}(L_k L_k)$ & 0 & 0 & 0 \\
Frobenius norm squared & 0 & 0 & 0 \\
Full spectrum of $L_k$ & $9.09\times10^{-13}$ & $1.82\times10^{-12}$ & $1.36\times10^{-12}$ \\
Vertex-local spectra & 0 & $4.55\times10^{-13}$ & $2.27\times10^{-13}$ \\
Incidence updates & 0 & 0 & 0 \\
\bottomrule
\end{tabular*}
\end{table}

Direct multiplication, the squared Frobenius norm, incidence updates and pair counts reproduced all 480 integer traces exactly. The largest discrepancy across both spectral calculations was $1.82\times10^{-12}$. Recomputing the quartiles after normalization reproduced all $5{,}595\times720=4{,}028{,}400$ stored local features at single precision.

\textbf{Agreement across radii.} The first two distinct zinc-centered donor clouds of VEBHUG (\texttt{VEBHUG\_SL}) in the archive have identical simplex counts and Betti numbers over $\mathbb F_{11}$ at all 40 radii. At least one second moment differs at 27 radii. At $1.6\,\angstrom$, both have $(f_0,f_1,f_2,f_3)=(26,25,0,0)$ and Betti vector $(7,6,0)$. The two clouds have 52 and 53 edge pairs sharing a vertex, giving $M_0=204/26$ and $206/26$, respectively.

We found 4,265 pairs with equal counts and Betti numbers at all 40 radii but different second moments at one or more radii. These pairs spanned 431 MOFs and occurred in 821 of the 12,079 framework--channel groups with multiple representatives. GUDHI gave identical counts, Betti numbers and traces in safe and exact precision for these clouds. For 4,202 pairs the sorted interatomic distances differed by less than $0.01\,\angstrom$ at every rank, compared with a maximum difference of $0.592\,\angstrom$ for VEBHUG. This comparison does not match atoms or establish differences in adsorption.

\textbf{Checks on larger neighborhoods.} For the 30 clouds used in Table~\ref{si-tab:scale}, we diagonalized the relative Laplacians at every vertex and used Eq.~\eqref{si-eq:explicit} to reconstruct the three traces at all 40 radii. All 3,600 values rounded to the integer results. Before division by $V$, the largest absolute discrepancy was $7.28\times10^{-12}$.

We used the same coordinates to check Theorem~\ref{si-thm:local} on Vietoris--Rips complexes. At thresholds of 1.5, 2.0, 2.5, 3.0, and $3.5\,\angstrom$, we included each simplex whose longest edge was at most the threshold, up to dimension four. Of 150 complexes, 43 contained 4-simplices, which contribute to $L_3$. Across degrees zero through three, the maximum absolute difference between the 600 reconstructed and integer traces was $2.27\times10^{-13}$. Explicit sparse Laplacians gave the same integer traces. Only alpha complexes were used for prediction.

\section{Model Comparisons and Prediction Errors}\label{si-sec:comparisons}
\subsection{Spectral Features and Pooling Rules}\label{si-sec:features}

\textbf{Matched Henry constant experiments.} We retained all 6,750 ERPH coordinates and used the same metal environments, 40 radii, three degrees and two summaries per degree. We changed either the local curves or the pooling rule. The first moments use $\tr(L_k)/V$. For the spectral gap we used the smallest strictly positive eigenvalue of $L_k$ without normalization, or zero if none exists. We computed each summary over distinct representatives. The interquartile range (IQR) is $Q_{3/4}-Q_{1/4}$.

\begin{table}[H]
\tabstyle
\caption{\textbf{Local features for Henry constants and uptake.} Scores are mean test $R^2$ over ten splits at model seed 13. For each gas and property, $\Delta$ is the alternative score minus the reference score (second moments with quartiles), computed before rounding. Wins gives the number of splits favoring the alternative. Local $p$ is the number of local features.}
\label{si-tab:variants}
\footnotesize\setlength{\tabcolsep}{1.8pt}
\begin{tabular*}{\linewidth}{@{\extracolsep{\fill}}lrrrrrrr@{}}
\toprule
Local features & Local $p$ & \Ntwo & $\Delta$ & Wins & \Otwo & $\Delta$ & Wins \\
\midrule
\multicolumn{8}{@{}l}{\emph{Henry constant}} \\
Second moments, quartiles & 720 & 0.81922 & 0.00000 & Ref. & 0.86552 & 0.00000 & Ref. \\
First moments, quartiles & 720 & 0.81813 & $-0.00109$ & 3/10 & 0.86505 & $-0.00047$ & 4/10 \\
Spectral gaps, quartiles & 720 & 0.80995 & $-0.00927$ & 1/10 & 0.85369 & $-0.01183$ & 1/10 \\
\midrule
Second moments, mean and max. & 720 & 0.81811 & $-0.00111$ & 5/10 & 0.86530 & $-0.00022$ & 3/10 \\
Second moments, median and IQR & 720 & 0.81693 & $-0.00229$ & 3/10 & 0.86269 & $-0.00283$ & 1/10 \\
\midrule
\multicolumn{8}{@{}l}{\emph{Uptake}} \\
Second moments, quartiles & 720 & 0.82761 & 0.00000 & Ref. & 0.88784 & 0.00000 & Ref. \\
First moments, quartiles & 720 & 0.82536 & $-0.00224$ & 1/10 & 0.88731 & $-0.00052$ & 3/10 \\
\bottomrule
\end{tabular*}
\end{table}

For the two Henry constants, replacing the second moments with gaps reduced $R^2$ by 0.00927 and 0.01183, respectively. For \Ntwo, the mean and maximum outperformed the quartiles on five splits. These exploratory comparisons provide little evidence for a unique choice of pooling rule. The first and second moments in Section~\ref{si-sec:proofs} gave similar test scores for both gases.

\textbf{Matched uptake experiments.} We extended the comparison to both uptake tasks using the same 6,750 ERPH features, 720 local features, splits and model seed. We recomputed both orders for all 62,288 representative clouds. After pooling, the second moments matched all stored inputs and the first moments matched the archived inputs for all 5,121 frameworks with Henry constants. Second moments gave higher test $R^2$ for uptake on nine splits for \Ntwo{} and seven for \Otwo. Across the four adsorption tasks at seed 13, mean test $R^2$ was 0.81980 for ERPH, 0.84896 with first moments and 0.85005 with second moments.

\clearpage
\subsection{Matched Test Results and Prediction Errors}\label{si-sec:results}

Local moments alone gave a mean test $R^2$ of 0.7633 for adsorption and 0.7042 for self-diffusion (Table~\ref{si-tab:paired}). Adding ERPH improved $R^2$ on all 80 task--split pairs, from 0.7337 to 0.8246 overall.
\begingroup
\setlength{\intextsep}{5pt}
\renewcommand{\arraystretch}{1.00}

\begin{table}[H]
\tabstyle
\caption{\textbf{Mean test $R^2$ on ten matched splits.} The model labeled \emph{Local only} uses the 720 spectral moment features. LSM combines them with ERPH. On each split $s$, $\Delta_s$ is the mean difference (LSM minus ERPH) over ten seeds. We report its mean $\Delta$, sample SD, range and number of wins ($\Delta_s>0$).}
\label{si-tab:paired}
\begin{tabular*}{\linewidth}{@{\extracolsep{\fill}}lrrrrrrrr@{}}
\toprule
Task & Local only & ERPH & LSM & $\Delta$ & SD$(\Delta_s)$ & Min & Max & Wins \\
\midrule
$K_{\mathrm{H}}$ (N$_2$) & 0.7331 & 0.7932 & 0.8184 & $+0.0252$ & 0.0127 & $+0.0081$ & $+0.0505$ & 10/10 \\
$K_{\mathrm{H}}$ (O$_2$) & 0.7692 & 0.8369 & 0.8654 & $+0.0285$ & 0.0062 & $+0.0187$ & $+0.0368$ & 10/10 \\
$U$ (N$_2$) & 0.7430 & 0.7936 & 0.8268 & $+0.0332$ & 0.0070 & $+0.0218$ & $+0.0468$ & 10/10 \\
$U$ (O$_2$) & 0.8078 & 0.8549 & 0.8871 & $+0.0322$ & 0.0088 & $+0.0201$ & $+0.0481$ & 10/10 \\
\midrule
$D_{1\,\mathrm{bar}}$ (N$_2$) & 0.6864 & 0.7945 & 0.7943 & $-0.0002$ & 0.0059 & $-0.0090$ & $+0.0071$ & 5/10 \\
$D_{1\,\mathrm{bar}}$ (O$_2$) & 0.7221 & 0.8093 & 0.8125 & $+0.0032$ & 0.0086 & $-0.0126$ & $+0.0144$ & 7/10 \\
$D_\infty$ (N$_2$) & 0.7069 & 0.7965 & 0.8007 & $+0.0042$ & 0.0068 & $-0.0070$ & $+0.0159$ & 7/10 \\
$D_\infty$ (O$_2$) & 0.7014 & 0.7828 & 0.7918 & $+0.0090$ & 0.0064 & $+0.0014$ & $+0.0194$ & 10/10 \\
\midrule
Overall & 0.7337 & 0.8077 & 0.8246 & $+0.0169$ & 0.0154 & $-0.0126$ & $+0.0505$ & 69/80 \\
\bottomrule
\end{tabular*}
\end{table}

\begin{figure}[H]
\centering
\includegraphics[width=\linewidth]{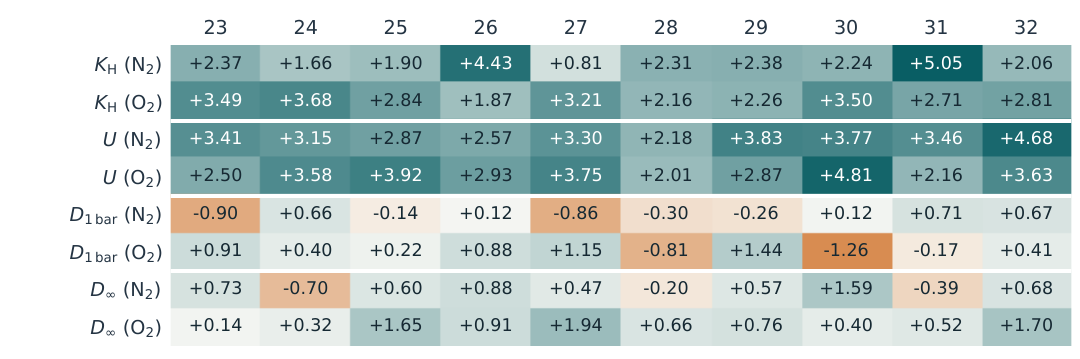}
\caption{\textbf{Changes in test $R^2$ by split seed.} Entries give $100\Delta_s$ in percentage points. Teal indicates a gain for LSM and orange a loss. All 40 adsorption comparisons favor LSM.}
\label{si-fig:gains}
\end{figure}

\begin{table}[H]
\tabstyle
\caption{\textbf{Prediction errors in the units of Section~\ref{si-sec:data}.} SD measures variation in mean $R^2$ across splits. MAE and RMSE average 100 fits. Neg.\ counts negative predictions. For LSM, $P_{50}$ and $P_{90}$ summarize absolute errors averaged over seeds per test occurrence. Low and High give mean $\widehat y-y$ in the bottom and top deciles of simulated test values.}
\label{si-tab:errors}
\footnotesize
\begin{tabular*}{\linewidth}{@{\extracolsep{\fill}}lrrrrrrrrrrrr@{}}
\toprule
& \multicolumn{4}{c}{Local only} & \multicolumn{8}{c}{LSM (ERPH + local moments)} \\
\cmidrule(lr){2-5}\cmidrule(l){6-13}
Task & SD & MAE & RMSE & Neg. & SD & MAE & RMSE & $P_{50}$ & $P_{90}$ & Low & High & Neg. \\
\midrule
$K_{\mathrm{H}}$ (N$_2$) & 0.0197 & 5.99 & 8.42 & 0 & 0.0150 & 4.73 & 6.95 & 3.02 & 11.66 & $+3.37$ & $-9.33$ & 0 \\
$K_{\mathrm{H}}$ (O$_2$) & 0.0097 & 6.18 & 8.99 & 0 & 0.0091 & 4.54 & 6.86 & 2.73 & 11.16 & $+3.14$ & $-9.89$ & 0 \\
$U$ (N$_2$) & 0.0222 & 5.76 & 8.18 & 0 & 0.0200 & 4.53 & 6.71 & 2.88 & 10.76 & $+3.80$ & $-8.51$ & 0 \\
$U$ (O$_2$) & 0.0186 & 5.50 & 7.95 & 0 & 0.0099 & 4.08 & 6.09 & 2.46 & 10.20 & $+2.93$ & $-7.63$ & 0 \\
\midrule
$D_{1\,\mathrm{bar}}$ (N$_2$) & 0.0222 & 4.17 & 5.70 & 9 & 0.0202 & 3.39 & 4.61 & 2.55 & 7.62 & $+3.31$ & $-4.69$ & 7 \\
$D_{1\,\mathrm{bar}}$ (O$_2$) & 0.0354 & 3.96 & 5.58 & 0 & 0.0288 & 3.26 & 4.58 & 2.31 & 7.28 & $+2.96$ & $-4.65$ & 0 \\
$D_\infty$ (N$_2$) & 0.0237 & 4.58 & 6.23 & 0 & 0.0159 & 3.76 & 5.13 & 2.79 & 8.42 & $+4.01$ & $-4.91$ & 0 \\
$D_\infty$ (O$_2$) & 0.0282 & 4.00 & 5.47 & 7 & 0.0204 & 3.34 & 4.57 & 2.41 & 7.39 & $+3.50$ & $-4.61$ & 0 \\
\bottomrule
\end{tabular*}
\end{table}
\endgroup

Adding local moments to ERPH raised mean test $R^2$ by 0.0298 for adsorption and 0.0041 for self-diffusion. For \Ntwo{} self-diffusion at 1~bar, $R^2$ fell by 0.0002, with five wins per model. We retained all negative predictions (16 for local moments alone and seven for LSM, Table~\ref{si-tab:errors}).

\section{Sensitivity Analyses}\label{si-sec:checks}

\textbf{Repeated structures.} Two entries for a gadolinium carboxylate framework (CSD refcodes XEGJIE and XEGJIE02) have identical ERPH and local features. We excluded a test entry whenever its counterpart occurred in training. In a second, broader check we excluded any test entry whose first six refcode letters also occurred in training. We rescored the retained predictions with the test mean recomputed for each subset. Neither check involved refitting.

\begin{table}[H]
\tabstyle
\caption{\textbf{Excluding related structures.} The exact-pair and prefix checks removed $n_e$ and $n_p$ test occurrences, respectively. $\delta_e$ gives the change in LSM $R^2$ after the exact-pair check. The three scores and $\Delta_p$ (LSM minus ERPH) use the prefix exclusion.}
\label{si-tab:overlap}
\begin{tabular*}{\linewidth}{@{\extracolsep{\fill}}lrrrrrrr@{}}
\toprule
Task & $n_e$ & $10^5\delta_e$ & $n_p$ & Local only & ERPH & LSM & $\Delta_p$ \\
\midrule
$K_{\mathrm{H}}$ (N$_2$) & 1 & $-0.87$ & 484 & 0.7071 & 0.7712 & 0.7993 & $+0.0280$ \\
$K_{\mathrm{H}}$ (O$_2$) & 6 & $-5.57$ & 524 & 0.7445 & 0.8184 & 0.8501 & $+0.0318$ \\
$U$ (N$_2$) & 0 & $0$ & 494 & 0.7173 & 0.7705 & 0.8081 & $+0.0376$ \\
$U$ (O$_2$) & 4 & $-3.07$ & 575 & 0.7896 & 0.8391 & 0.8751 & $+0.0360$ \\
\midrule
$D_{1\,\mathrm{bar}}$ (N$_2$) & 1 & $-2.46$ & 518 & 0.6533 & 0.7764 & 0.7752 & $-0.0012$ \\
$D_{1\,\mathrm{bar}}$ (O$_2$) & 3 & $-3.22$ & 518 & 0.6994 & 0.7958 & 0.7985 & $+0.0027$ \\
$D_\infty$ (N$_2$) & 1 & $-2.53$ & 493 & 0.6865 & 0.7828 & 0.7868 & $+0.0040$ \\
$D_\infty$ (O$_2$) & 0 & $0$ & 524 & 0.6680 & 0.7600 & 0.7696 & $+0.0096$ \\
\bottomrule
\end{tabular*}
\end{table}

Removing the 16 exact-pair occurrences changed each task's mean LSM $R^2$ by less than $0.00006$. After excluding 4,130 of 40,770 occurrences by prefix, mean test $R^2$ fell to 0.7082 for local moments alone, 0.7893 for ERPH and 0.8078 for LSM. Different prefixes can still represent similar framework families.

\textbf{Spatial scales.} We retained every second radius of the original curves, giving 20 radii from 0 to $7.6\,\angstrom$. Separately, we rebuilt clouds and equivalence classes from the same CIFs at three cutoffs and sampled all three sets on the original 40-point grid from 0 to $7.8\,\angstrom$. ERPH always uses 250 radii from 0 to $24.9\,\angstrom$.

\begin{table}[H]
\tabstyle
\caption{\textbf{Henry constant sensitivity at model seed 13.} The two blocks vary filtration spacing and neighborhood cutoff, respectively. Within each block, $\Delta$ is the change in mean test $R^2$ from the first row (Ref.). Wins counts how often the alternative outperformed that reference on the same ten splits.}
\label{si-tab:grid}
\footnotesize
\begin{tabular*}{\linewidth}{@{\extracolsep{\fill}}lrrrrrrr@{}}
\toprule
Setting & Local $p$ & \Ntwo & $\Delta$ & Wins & \Otwo & $\Delta$ & Wins \\
\midrule
Archived, $0.2\,\angstrom$ & 720 & 0.81922 & 0.00000 & Ref. & 0.86552 & 0.00000 & Ref. \\
Archived, $0.4\,\angstrom$ & 360 & 0.81974 & $+0.00052$ & 5/10 & 0.86692 & $+0.00140$ & 8/10 \\
\midrule
Rebuilt, $10\,\angstrom$ & 720 & 0.81898 & 0.00000 & Ref. & 0.86506 & 0.00000 & Ref. \\
Rebuilt, $8\,\angstrom$ & 720 & 0.80804 & $-0.01094$ & 1/10 & 0.85120 & $-0.01387$ & 0/10 \\
Rebuilt, $12\,\angstrom$ & 720 & 0.82191 & $+0.00293$ & 7/10 & 0.86726 & $+0.00220$ & 6/10 \\
\bottomrule
\end{tabular*}
\end{table}

The 5,121 frameworks with a Henry constant yielded 56,773, 58,657 and 60,118 clouds at cutoffs of 8, 10 and $12\,\angstrom$, with median sizes of 49, 88 and 152 vertices. Both gases scored lower at $8\,\angstrom$ and slightly higher at $12\,\angstrom$ than at $10\,\angstrom$.

Reusing the 58,536 clouds retained locally for the Henry tasks reproduced all 7,024,320 integer traces exactly. Rebuilding from CIFs at $10\,\angstrom$ changed at least one local feature in 1,285 frameworks and the class counts in 75. Small coordinate changes can alter a nearly degenerate triangulation. The change in mean $R^2$ was $-0.00023$ for \Ntwo{} and $-0.00045$ for \Otwo{}. Only the cutoff comparison uses the rebuilt reference.

\section{Computational Details and Reproducibility}\label{si-sec:compute}

\textbf{Verification of the update.} Section~3.3 of the article derives the update by counting new pairs. The implementation uses the equivalent sum of squares in Eq.~\eqref{si-eq:z}. Each facet $\tau$ of a new $j$-simplex $\sigma$ gains one coface. Writing $d=d_j^{\mathrm{old}}(\tau)$, the change in its squared count is $(d+1)^2-d^2=2d+1$. Thus
\begin{equation}
 \Delta Z_j=j(j+1)+\sum_{\tau\prec\sigma}\big(2d_j^{\mathrm{old}}(\tau)+1\big).
 \label{si-eq:increment}
\end{equation}
The $j+1$ unit increments combine with $j(j+1)$ to give the constant $(j+1)^2$ in the pair-count formula.

\begin{table}[H]
\tabstyle
\caption{\textbf{Cost of computing all 480 traces for the four WIRMOB donor clouds.} Timings cover 40 radii and three degrees. Peak is the median of three separate allocation measurements.}
\label{si-tab:timing}
\begin{tabular*}{\linewidth}{@{\extracolsep{\fill}}lrrrr@{}}
\toprule
Method & $Q_1$ (ms) & Median (ms) & $Q_3$ (ms) & Peak (KiB) \\
\midrule
Eigenvalues & 57.78 & 61.82 & 63.32 & 603.7 \\
Frobenius & 28.75 & 29.25 & 30.55 & 602.9 \\
Incidences & 1.55 & 1.58 & 1.66 & 33.3 \\
\bottomrule
\end{tabular*}
\end{table}

We reused four sorted GUDHI 3.13.0 filtrations~\cite{si-gudhi} with 17 to 19 vertices. Both dense methods assembled boundaries and Laplacians at each radius, then summed squared eigenvalues or squared entries. Timings exclude parsing, triangulation, pooling and training. We rotated the methods over 12 runs after one warm-up each, using one BLAS thread on an Intel Core Ultra 9 275HX with Python 3.13.9 and NumPy 2.3.5. Python's \texttt{tracemalloc} can miss native workspaces.

\textbf{Effect of neighborhood size.} From 62,288 representative clouds, we selected 30 clouds from distinct MOFs. For each size in Table~\ref{si-tab:scale}, in increasing order, we shuffled eligible clouds with NumPy's default generator (seed 20261227) and took the first five from previously unused frameworks.

\begin{table}[H]
\tabstyle
\caption{\textbf{Computation time by neighborhood size.} Each row gives medians over five clouds with $V$ vertices. $I$ counts simplex--facet incidences through $7.8\,\angstrom$. The five method columns exclude shared setup and cover 120 traces per cloud ($\tr(L_k^2)$ for $k=0,1,2$ at 40 radii). Matrix-free methods update facet counts as simplices enter or recompute them at each radius. The Frobenius methods sum squared matrix entries. The eigensolver method sums squared eigenvalues. Bold marks the fastest method in each row. Dense Frobenius and dense eigensolver calculations were performed only for $V\leq80$ because their memory and computational costs increase rapidly with neighborhood size. Dashes indicate intentionally omitted runs.}
\label{si-tab:scale}
\footnotesize
\begin{tabular*}{\linewidth}{@{\extracolsep{\fill}}ccccccccc@{}}
\toprule
\multicolumn{2}{@{}c}{Neighborhood} & \multicolumn{2}{c}{Shared setup (ms)} & \multicolumn{2}{c}{Matrix-free (ms)} & \multicolumn{3}{c@{}}{Explicit Laplacian (ms)} \\
\cmidrule(r){1-2}\cmidrule(lr){3-4}\cmidrule(lr){5-6}\cmidrule(l){7-9}
Vertices & Incidences & Alpha & Facet & Incremental & Full & Sparse & Dense & Dense \\
$V$ & $I$ & filtration & indexing & updates & recount & Frobenius & Frobenius & eigensolver \\
\midrule
20 & 620 & 0.471 & 0.190 & \textbf{0.055} & 0.193 & 13.88 & 2.935 & 7.710 \\
40 & 1,817 & 1.290 & 0.388 & \textbf{0.088} & 0.242 & 16.38 & 14.23 & 50.46 \\
80 & 4,396 & 2.409 & 0.828 & \textbf{0.163} & 0.344 & 24.73 & 247.21 & 686.83 \\
120 & 7,786 & 3.875 & 1.466 & \textbf{0.254} & 0.483 & 35.14 & --- & --- \\
160 & 10,123 & 5.517 & 1.757 & \textbf{0.356} & 0.559 & 40.71 & --- & --- \\
240 & 16,110 & 8.277 & 2.747 & \textbf{0.526} & 0.817 & 71.35 & --- & --- \\
\bottomrule
\end{tabular*}
\end{table}

At $V=80$, incremental updates took 0.163~ms per cloud, compared with 0.344~ms for a full recount and 686.83~ms for dense diagonalization. The shared alpha filtration and facet indexing took 2.409 and 0.828~ms, respectively.

\newpage\textbf{Implementation and timing.} For the vectorized updates, we used a stable sort to group incidences by facet. Within each group the zero-based rank gives the number of earlier cofaces in Eq.~\eqref{si-eq:increment}. We restored entry order and used cumulative sums to obtain the traces at the sampled radii. This implementation uses $O(I)$ additional storage and includes the grouping sort. The direct sweep described in the article needs only one counter per facet in addition to its input and output.\par Recounting uses \texttt{bincount} at each radius. The matrix methods assemble signed boundaries and Laplacians at each radius. We used the same processor and one BLAS thread with SciPy 1.16.3. After one warm-up, we randomized method order in three rounds and took the median time per cloud. Each round averaged 15 calls for each counting method and one call for each matrix method. At 240 vertices, median peak allocations measured separately with \texttt{tracemalloc} were 411~KiB for updates, 89~KiB for recounting, and 2,480~KiB for sparse assembly. Table~\ref{si-tab:timing} includes facet processing for all four clouds in each timing, whereas Table~\ref{si-tab:scale} separates indexing from evaluation.

\textbf{Features and splits.} We stored the 720 local features in order of channel, quartile, degree and radius, with radius varying fastest. For each split seed $s=23,\ldots,32$, we called \texttt{train\_test\_split} twice with the same seed. We first held out 20\% of each task's rows, then divided those rows equally between validation and testing (Table~\ref{si-tab:sets}). We standardized the inputs and untransformed responses using training statistics alone. The validation set played no role in fitting.

\textbf{Regression.} We fitted \texttt{GradientBoostingRegressor} in scikit-learn 1.7.2~\cite{si-friedman2001,si-pedregosa2011} with squared loss, 10,000 trees of maximum depth seven, learning rate 0.005, subsampling fraction 0.5, and minimum split and leaf sizes of two and one. The square-root rule gave 26 candidate features per node for local moments alone, 82 for ERPH and 86 for LSM. All three models used the same splits and model seeds $u=13,\ldots,22$.

\textbf{Test metrics.} For test set $T_s$ of size $n_s$, write $e_i=\widehat y_{i,s,u}-y_i$ in the original units and $\overline y_s=n_s^{-1}\sum_{i\in T_s}y_i$. With all sums over $i\in T_s$, we computed
\begin{equation}
 R^2_{s,u}=1-\frac{\sum_i e_i^2}{\sum_i(y_i-\overline y_s)^2},\qquad
 \mathrm{MAE}_{s,u}=\frac{\sum_i |e_i|}{n_s},\qquad
 \mathrm{RMSE}_{s,u}=\sqrt{\frac{\sum_i e_i^2}{n_s}}.
\end{equation}
For each metric $A$ we averaged first over model seeds, $\overline A_s=10^{-1}\sum_u A_{s,u}$, then over splits, $\overline A=10^{-1}\sum_s\overline A_s$. Each task contributes one eighth of the overall mean.

\textbf{Reproduction.} We evaluated 2,580 fits, comprising 800 each for ERPH, local moments alone and LSM, 160 additional fits for the two Henry constants, and 20 first-moment fits for uptake. The seed-13 second-moment results in Table~\ref{si-tab:variants} reuse the main LSM fits. Test sets overlap across splits, so split statistics are descriptive.

\begingroup
\phantomsection
\addcontentsline{toc}{section}{References}
\footnotesize
\let\oldbib\thebibliography
\renewcommand{\thebibliography}[1]{\oldbib{#1}\setlength{\itemsep}{2pt}\setlength{\parskip}{0pt}}

\endgroup

\end{document}